# Detecting strategic bidding and market manipulation in electricity markets: An ARMAX–GARCH anomaly-detection framework with evidence from Turkiye

**Erkan Erdogdu**

Energy Market Regulatory Authority, Ankara, Turkiye

## Abstract

This study develops an integrated ARMAX–GARCH anomaly-detection framework for identifying potential strategic bidding and manipulation in day-ahead electricity and other energy-commodity markets. By combining econometric modeling of fundamentals with conditional volatility dynamics, the framework distinguishes between normal, fundamentals-driven price movements and anomalies indicative of strategic behavior. Using Turkiye’s day-ahead electricity market as a detailed case study of an emerging liberalized system, the analysis demonstrates how the method can uncover hidden irregularities within auction-based commodity exchanges. The results show that price anomalies—defined as statistically significant deviations unexplained by fundamentals—cluster systematically during low-liquidity hours and intensify during periods of external stress, such as pandemic disruptions or global energy crises. These findings challenge the view that commodity-price volatility is purely random, revealing that market design and participant behavior jointly shape observed dynamics. The model further indicates that greater renewable generation and higher system capacity mitigate the probability of anomalous outcomes, underscoring the stabilizing role of supply diversification. Beyond its national context, the study contributes to the broader literature on commodity-market volatility, market power, and regulatory surveillance, showing how econometric diagnostics can serve as early-warning instruments for policymakers and market operators. By linking volatility modeling with enforcement analytics, the proposed methodology offers a replicable blueprint for monitoring strategic conduct and strengthening integrity across global energy-commodity markets.

## Publication details

E-mail: erkan@erdogdu.net, eerdogdu@epdk.gov.tr | ORCID: 0000-0001-6788-1090

# 1 Introduction

Electricity markets, though intended for cost-based bidding, often permit market-power exercise. Empirical studies reveal frequent strategic distortions. It is alleged that Turkish day-ahead generators withheld capacity or declared false outages to raise prices (Durmaz et al., 2024). Even minor output cuts under inelastic supply cause sharp price spikes, as seen in California’s wholesale market, where inefficiencies were decomposed into production costs, competitive rents, and market-power components (Borenstein et al., 2002). Similar behavior appeared in the English pool and U.S. duopolies (Hortaçsu and Puller, 2008; Wolfram, 1999) and across other regions, where strategic bidding and cross-market gaming produced persistent anomalies (Clements et al., 2016; Suarez, 2022). Such distortions erode efficiency and inflate consumer costs, demanding rigorous anomaly detection.

This study analyzes Turkiye’s day-ahead electricity market (DAM) and introduces an ARMAX–GARCH framework for detecting anomalous prices. The model links hourly clearing prices to past dynamics and exogenous fundamentals—fuel costs, renewables, demand, capacity, and the regulatory ceiling. Using over 66,000 hourly observations (Dec 2017–Jun 2025), it captures seasonal and shock effects, including COVID-19 and the 2022 energy crisis. The Turkish DAM—a centrally managed uniform-price auction affected by renewable volatility—offers an underexamined case resembling European markets where spatial interactions shape outcomes (Abate and Haldrup, 2017; Miskiw et al., 2025).

The framework contributes theoretically and practically. It extends the ARCH/GARCH tradition (Bollerslev, 1986; Engle, 1982) to anomaly detection in energy markets and provides regulators with quantitative monitoring tools. Graf et al. (2021) stress integrating econometric detection with rule refinement, complementing indices such as RSI and the Return on Withholding Capacity Index (Bataille et al., 2019). Because electricity prices affect consumers and producers, detecting strategic bids promotes fair outcomes. Yet earlier Turkish reforms showed regulators often lagged behind liberalization, leaving monitoring gaps (Erdogdu, 2007).

Although prior work documents strategic withholding in Turkiye’s DAM (Durmaz et al., 2024), no standard statistical method identifies such anomalies. This study tackles specific questions: What model best captures the fundamentals-driven price process in Turkiye? How do we distinguish routine volatility from outlier price events? To answer these, we estimate competing time-series specifications (ARMAX–GARCH versus benchmarks), derive standardized residuals to flag extreme deviations, and analyze the predictors of these anomalies (e.g. hour of day, demand level) using auxiliary regressions. The objective is to systematically identify hours when actual prices significantly exceed model expectations, pointing to potential strategic bidding.

The study offers conceptual and empirical advances. Conceptually, it integrates ARMAX–GARCH modeling of fundamentals to isolate unexplained shocks and link statistics to market surveillance. Methodologically, calibration to Turkish data highlights volatility clustering, tail risks, and structural factors omitted by simpler models—findings consistent with asymmetric volatility in European DAMs (Erdogdu, 2016) and shared intraday determinants (Thomaidis et al., 2019). Empirically, the framework shows anomalies cluster in off-peak or stress periods and that fundamentals shape manipulation likelihood. These insights help operators and regulators target surveillance and rule design. Aligning with broader policy reform views (Erdogdu, 2025), the study emphasizes analytical oversight and institutional capacity building. By yielding an early-warning metric of suspect pricing, it supports integrating quantitative analytics into enforcement priorities.

The paper proceeds as follows: Section 2 reviews strategic-bidding and detection literature; Section 3 outlines Turkiye’s market structure; Section 4 details data and econometric methods; Section 5 reports results and robustness; Section 6 interprets policy implications; Section 7 concludes.

# 2 Literature review on analytical frameworks for detecting market manipulation

## 2.1 Strategic bidding and price distortions

Electricity markets permit cost-based bids but structural limits create scope for market power. Empirical studies show producers manipulate prices through strategic bidding, withholding, or false capacity reports. Liquidity constraints and asymmetric information yield systematic deviations from competitive bids in Europe and North America (Forbes and Zampelli, 2014; Thomaidis and Biskas, 2021). Large Spanish firms still bid above cost despite caps (Ciarreta and Espinosa, 2009). In Turkiye, generators withheld capacity to raise prices (Durmaz et al., 2024). False outages and transmission manipulation similarly distort price discovery (Pirrong, 2017). Under inelastic supply and peak demand, small output cuts trigger sharp spikes, as confirmed in California, Sweden, and Ireland (Joskow and Kahn, 2002; Teirilä and Ritz, 2019). Similar patterns occur in other energy markets. In Queensland, generators rebid after spikes to capture rents (Clements et al., 2016); in California, traders used uneconomic convergence bids to inflate congestion values (Hopkins, 2020). MISO participants sometimes traded against fundamentals for later gains (Birge et al., 2018). In Colombia, privatization initially raised bids before competition curbed them (Suarez, 2022). Across cases, repeated deviations—physical or financial—produce the price anomalies analytical detection aims to identify.

Tiwari et al. (2022) show manipulation leaves “unusual changes in the supply curve.” Lu and Suthaharan (2023) find high-frequency clustering of spikes from liquidity shortages and correlated volatility, enabling tacit coordination. Tactics include capacity withdrawal, inflated offers, or complex block bids. Because prices form at supply-demand intersections, these behaviors create visible “steps” in bid stacks, spurring redesign proposals integrating renewables and conventional units (Bigerna and Bollino, 2016). Repeated interactions in concentrated markets also foster tacit collusion, as seen in Alberta’s ancillary-service bids (Brown et al., 2023). Both overt and subtle coordination yield statistically detectable distortions.

## 2.2 Econometric detection methods

Detecting manipulation demands isolating fundamental drivers from anomalies. Volatility-based time-series models are key. ARCH (Engle, 1982) and GARCH (Bollerslev, 1986) link conditional variance to past shocks and underpin electricity-price analysis. The ARMAX–GARCH specification, which adds exogenous factors (fuel costs, demand, renewables, capacity), remains standard. Excess conditional variance or residuals beyond fundamentals signal anomalies.

Later extensions model tail risk and regime change explicitly. Quantile and structural-break methods capture policy shifts, and regime-switching or jump-diffusion handle price spikes. Laudagé et al. (2024) find structural breaks in Austria after 2021; Uniejewski (2025) uses smoothing quantile averaging to anticipate crisis shocks; Chęć et al. (2025) extract seasonal components to improve volatile forecasts. Volatility clustering, heavy tails, and non-linearity thus define power-price data and magnify manipulation signals.

Machine-learning and hybrid approaches extend econometric detection. Tiwari et al. (2022) use unsupervised outlier algorithms on bid curves to spot patterns missed by linear models. Li et al. (2015) apply a value-at-risk test to California data and find reforms reduced arbitrage profits, signaling greater efficiency. Together, econometric and learning methods establish a “normal” baseline; statistical deviations suggest strategic behavior.

## 2.3 Regulatory and monitoring frameworks

Quantitative detection works only within institutional oversight. Legal frameworks like the EU’s REMIT prohibit actions creating artificial prices. Regulators operationalize this via structural and behavioral screens: the Residual Supply Index (RSI) gauges a firm’s pivotality (RSI $< 1 \Rightarrow$ market power), and conduct-impact tests measure a bidder’s price influence. Breaches trigger investigation.

Graf et al. (2021) outline tiered monitoring: failed screens trigger mitigation. U.S. markets use automatic bid caps via reference-price or two-stage tests; Europe relies on ex-post review or “must-run” designations, tolerating limited power. Because full elimination is impossible, Mayes et al. (2012) stress ex-ante audits by independent monitors. Oversight blends structural and behavioral analyses—spike algorithms, anomaly scores, and forensic checks. Since intent is hard to prove, enforcement relies on converging indicators: anomalies, RSI breaches, and spikes.

## 2.4 Structural market features and policy implications

System characteristics shape manipulation risk. Renewable intermittency increases volatility and scarcity. Rising renewable penetration makes net load more volatile and congestion more common, creating local market power even with zonal pricing (Graf et al., 2021). Capacity behind a constraint preserves influence regardless of pricing design. Structured day-ahead auctions reduce volatility compared with real-time markets (Mayer and Trück, 2018). Manipulation found in spot markets is less viable in forward contracts, where randomization and duration curb gaming (Prete et al., 2019).

Price caps and reliability rules mitigate extremes but not incentives. Offer limits restrain outliers yet permit supra-competitive bids below the ceiling (Graf et al., 2021). Reforms like nodal pricing, capacity markets, or real-time transparency reduce—but cannot remove—manipulation risk. Policymakers should pair econometric anomaly detection with continual rule revision for adaptive oversight.

## 2.5 Integrative perspective

Across jurisdictions and methodologies, several themes emerge. Empirical evidence from markets in North America, Europe, Asia, and Latin America shows that strategic bidding and cross-market financial behavior create persistent deviations from competitive equilibrium (Clements et al., 2016; Durmaz et al., 2024; Suarez, 2022). Econometric models from Engle (1982) and Bollerslev (1986) through modern machine-learning frameworks (Chęć et al., 2025; Tiwari et al., 2022; Uniejewski, 2025) offer the statistical foundation for identifying such anomalies. Institutional research (Graf et al., 2021; Mayes et al., 2012) highlights the regulatory mechanisms translating these signals into enforcement. Together, they motivate an integrated ARMAX–GARCH anomaly-detection framework: econometric modeling identifies unexplained price shocks, structural indices gauge potential market power, and regulatory review validates manipulative intent. This synthesis aligns with recent calls (Birge et al., 2018; Hopkins, 2020; Pirrong, 2017) for cross-disciplinary detection combining quantitative analytics, institutional monitoring, and policy design.

# 3 Institutional and operational structure of Turkiye’s day-ahead market

Turkiye’s day-ahead market operates as a centralized spot exchange regulated by EPDK. TEIAS, the state transmission operator, manages grid balancing and real-time markets. Energy Exchange Istanbul (EXIST, est. 2015) holds the operating license and administers day-ahead, intraday, and futures trading plus settlements. Hourly day-ahead scheduling began in 2009 and was formalized in 2011; on 1 September 2015 EXIST took clearing responsibility from TEIAS’s Market Financial Settlement Center. EXIST’s auction platform matches bids, and TEIAS uses the schedule for dispatch and reserve planning.

Licensed generators, suppliers, and eligible consumers submit hourly bids for the following day via EXIST. Bids are sell (generation) or buy (load) offers: quantities are negative for sales, positive for purchases, in 0.1 MWh lots. Each bid includes up to 64 price–quantity points (≈32 per side), forming hourly stepwise supply or demand curves. Accepted purchase volumes decline with price, and accepted sales rise. Generators bid near marginal cost, while buyers bid by willingness to pay (EXIST, 2016).

When submissions close at 11:30 a.m. local time, EXIST aggregates all bids and determines prices through a merit-order auction, ranking supply offers in ascending order and demand bids in descending order. Their intersection defines the market-clearing or System Marginal Price (SMP), at which all sellers bidding at or below and all buyers bidding at or above trade at a single hourly uniform price. The algorithm maximizes total welfare while maintaining supply-demand balance. All 24-h bids must be submitted by 11:30 a.m. on the preceding day and can be modified until that deadline. After closure, EXIST’s optimization engine clears the market and releases results around 12:30 p.m., publishing hourly clearing prices and accepted quantities to allow participants to finalize their schedules. EXIST manages financial settlements, while TEIAS oversees physical dispatch and reserve planning for the following day. Key market rules include 0.1 MWh lot sizes, a 0 TL/MWh price floor (prohibiting negative prices), and a regulatory ceiling (see Appendix 1). When demand exceeds supply, prices rise to the ceiling; when supply surpasses demand, they fall to the floor. Generators’ bids incorporate technical constraints such as thermal minimum output, and EXIST ensures cleared volumes respect plant limits. As illustrated in Fig. 1, both nominal and real price ceilings in Turkiye’s day-ahead market have fluctuated substantially since 2018, with real ceilings showing pronounced volatility relative to nominal caps. Overall, Turkiye’s day-ahead electricity market functions as a centralized hourly auction operated by EXIST, where uniform pricing and price-cap rules underpin the empirical analysis that follows.

# 4 Data description and empirical strategy

## 4.1 Dataset construction and variable definitions

The empirical analysis in this study relies on an extensive hourly dataset (66,456 hourly observations) covering the period from 1 December 2017 to 30 June 2025. The dataset was compiled from multiple official and publicly accessible sources, primarily the Energy Exchange Istanbul (EXIST) Transparency Platform, complemented by consumer price index data from the Turkish Statistical Institute (TUİK) and international energy price indicators obtained from investing.com and ember-energy.org. All time series were harmonized at an hourly frequency (indexed by the variable *date_hour*) and expressed in consistent real terms to ensure comparability across variables and over time.

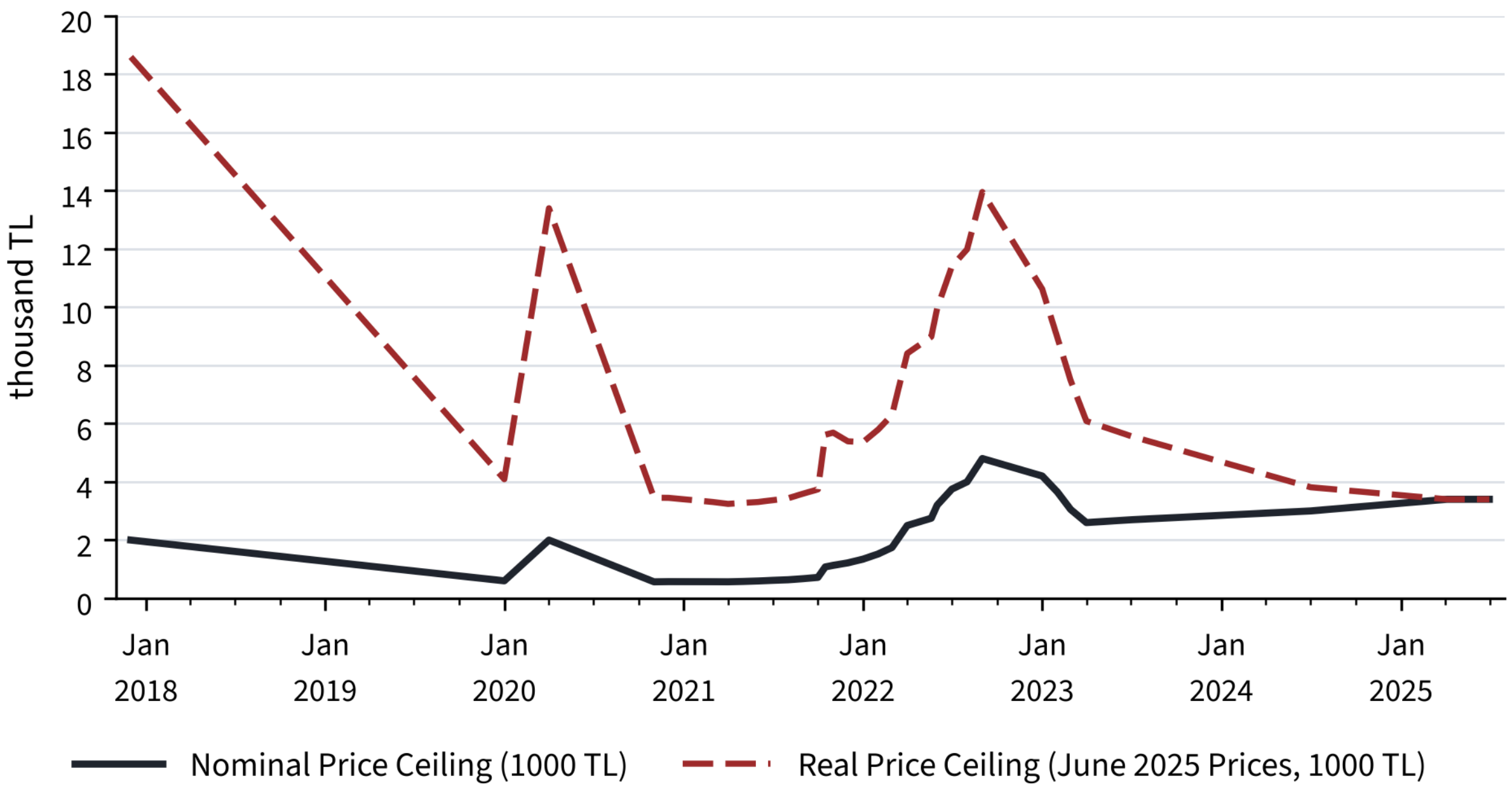

**Fig. 1.** Evolution of nominal and real price ceilings in the Turkish DAM

The dependent variable of the study is the market clearing price (**price**) in Turkiye’s day-ahead electricity market. Nominal prices (quoted in TL per megawatt-hour, MWh) were deflated using the consumer price index (2003 = 100) and rescaled to June 2025 prices, expressed in thousand TL per MWh (1000 TL/MWh). This adjustment eliminates the effects of inflation and allows for a consistent real-price interpretation over the entire eight-year horizon. The main supply-side variable, matched bid/offer **quantity**, represents the total accepted generation offers in each hourly auction. Originally measured in MWh, quantity was converted into gigawatt-hours (GWh) for comparability of scale. Together, these two variables reflect the fundamental dynamics of market clearing and form the basis for identifying anomalous or potentially strategic bidding behavior in the Turkish day-ahead market.

In addition to these core variables, several explanatory variables were included to control for structural, cost, and temporal factors influencing price formation. **Renewable output** (*renewables*) is measured in GWh and captures fluctuations in intermittent supply. The **European wholesale electricity price** (*eu_elec*), represented by the German day-ahead market price in EUR/MWh, serves as a proxy for continental electricity-price dynamics and potential cross-border effects. The **European natural gas price** (*eu_gas*), proxied by the Dutch TTF benchmark in EUR/MWh, reflects short-term variations in fuel costs for gas-fired plants. The **European coal price** (*eu_coal*), measured by the Rotterdam coal index in USD per tonne, accounts for changes in alternative thermal generation costs. The **price ceiling** (*ceiling*) corresponds to hourly upper price limits set by the Turkish regulator (deflated to real June 2025 terms and expressed in 1000 TL/MWh). Finally, **total available capacity** (*capacity*), defined as the sum of hourly, block, and flexible offer quantities at the maximum clearing price step, provides a measure of the system’s short-run supply availability and bidding intensity.

Several dummy variables were incorporated to account for structural breaks and cyclical patterns. A COVID-19 dummy (*covid*) takes the value 1 for the period March 2020 through May 2023 to capture market distortions caused by the pandemic. Similarly, a Russia–Ukraine war dummy (*ru_war*) equals 1 for the period after 24 February 2022 to control for the geopolitical shock that affected European fuel markets and, in turn, influenced Turkish power prices. In addition, a full set of hourly dummy variables (*h_00_01* through *h_23_24*) was included to model intraday demand and price cycles, reflecting recurring hourly consumption and generation patterns in the day-ahead market.

All variables obtained from the EXIST Transparency Platform were initially reported in MWh and converted to GWh for uniformity across the dataset. Price-related variables were adjusted to real June 2025 values using the consumer price index. The resulting dataset comprises more than 66,000 hourly observations (roughly 2800 days), providing one of the most detailed and granular publicly available records of Turkiye’s day-ahead electricity market. This comprehensive dataset forms the empirical foundation for the econometric modeling and the detection of potential patterns of strategic bidding and price manipulation in the subsequent analysis.

The descriptive statistics show that the market clearing price exhibits substantial hourly variation, with a mean of 3.37 (in 1000 TL/MWh, June 2025 prices), a standard deviation of 2.48, and a range from 0 up to 14.36 (see Appendix 2). The matched bid/offer quantity, representing hourly traded volume, averages 21.21 GWh with a minimum of 9.64 GWh and a maximum of 36.93 GWh. Renewable generation accounts for a significant share of total supply, averaging 13.25 GWh per hour but with noticeable variability (SD = 4.06 GWh) between 2.13 and 27.39 GWh, reflecting the intermittency of renewable sources.

International fuel-price variables also display wide dispersion, consistent with the volatility of global energy markets. The European natural gas price (*eu_gas*, Dutch TTF) has a mean of 42.72 EUR/MWh and a high standard deviation of 43.67; extreme hourly values range from 3.51 to 339.20 EUR/MWh. The European wholesale electricity price (*eu_elec*, Germany) averages 87.83 EUR/MWh with a standard deviation of 90.86, ranging between −316.4 and 867.85 EUR/MWh. Coal prices (*eu_coal*, Rotterdam index) are relatively more stable by comparison, with a mean of 120.20 USD/tonne and SD of 78.54. The domestic price ceiling averages 9.17 (in 1000 TL/MWh) and ranges from 3.09 to 19.13, reflecting gradual revisions of regulatory limits over time. Total available capacity averages 30.62 GWh and spans from 10.44 to 49.45 GWh, suggesting that supply flexibility varies considerably across hours and seasons.

Two dummy variables summarize major structural disruptions in the sample. The *covid* dummy (1 from March 2020 to May 2023) has a mean of 0.43, indicating that approximately 43% of the observations correspond to pandemic conditions. The *ru_war* dummy (1 after 24 February 2022) has a mean of 0.18, showing that nearly one-fifth of the observations fall within the Russia–Ukraine war period. The hourly dummies (h_00_01, ..., h_23_24) are uniformly distributed, each equal to 1 for roughly 4.17% of the hours (one twenty-fourth of the dataset), and collectively they control for systematic intraday price and demand cycles.

Overall, the descriptive evidence reveals large variability across both domestic and international market indicators. This is consistent with the view that short-term supply shocks, demand fluctuations, and input-cost disturbances interact dynamically to determine hourly electricity prices in the Turkish day-ahead market.

## 4.2 Modeling approach

We compare multiple dynamic time-series models to ensure robustness in capturing the price formation and volatility dynamics of the market. In particular, we consider (i) an ARMAX–GARCH model that includes exogenous fundamentals in the mean and a GARCH variance specification, (ii) a purely autoregressive integrated moving-average (ARIMA) model for the mean, and (iii) a seasonal ARIMAX (SARIMAX) model that captures intraday (24-h) cycles via seasonal AR and MA terms. The ARMAX–GARCH framework is motivated by the need to model both the linear mean effects of supply/demand fundamentals and the clustering of volatility typical of electricity prices, while SARIMAX serves as a benchmark capturing regular hourly seasonality without explicit volatility modeling. The ARIMA or ARMA variants provide a baseline mean-dynamics model without exogenous regressors. Comparing these specifications allows us to determine whether exogenous cost and supply factors or simple seasonal patterns best explain price variations, and whether conditional heteroskedasticity is statistically important. Prior to estimation, we test the time-series properties of each variable for unit roots. The Augmented Dickey–Fuller (ADF) test is used to test the null hypothesis that a series contains a unit root. For example, the ADF regression can be written as

$$\Delta y_t = \alpha + \beta t + \gamma y_{t-1} + \sum_{i=1}^{p-1} \delta_i \Delta y_{t-i} + \varepsilon_t \tag{1}$$

where $\Delta y_t = y_t - y_{t-1}$, and $\alpha$ and $\beta$ allow for a constant and deterministic time trend. The error term $\varepsilon_t$ is assumed to be white noise. The null hypothesis is $\gamma = 0$, implying the presence of a unit root, while $\gamma < 0$ suggests stationarity. Optimal lag order $p$ is selected to minimize residual autocorrelation.

Once stationarity is assessed, we consider multiple model classes. The baseline specification is an ARMAX($p$, $q$) model with $r$ exogenous regressors, given by:

$$P_t = \alpha_0 + \sum_{i=1}^{p} \phi_i P_{t-i} + \sum_{j=1}^{q} \theta_j \epsilon_{t-j} + \sum_{k=1}^{r} \beta_k X_{k,t} + \epsilon_t \tag{2}$$

where $P_t$ denotes the market-clearing price at time $t$, $X_{k,t}$ is a set of exogenous market fundamentals, and $\varepsilon_t$ is the innovation term. For comparison, we estimate ARIMA models with no exogenous variables and SARIMAX models that account for seasonality by incorporating seasonal autoregressive and moving-average terms:

$$\Phi(B^s)\phi(B)(1-B)^d(1-B^s)^D y_t = \Theta(B^s)\theta(B)\varepsilon_t \tag{3}$$

Here, $B$ is the backshift operator, $s = 24$ denotes daily seasonality, and $\phi(B)$, $\theta(B)$, $\Phi(B^s)$, and $\Theta(B^s)$ represent the non-seasonal and seasonal AR and MA polynomials respectively.

To capture volatility clustering, we incorporate a GARCH($m$, $n$) process for the conditional variance of the residuals. The simplest GARCH(1,1) specification is given by:

$$h_t = \omega + \alpha_1 \epsilon_{t-1}^2 + \beta_1 h_{t-1} \tag{4}$$

where $h_t = \text{Var}(\varepsilon_t \mid \text{F}_{t-1})$, and the parameters satisfy $\omega > 0$, $\alpha_1 \geq 0$, $\beta_1 \geq 0$. This allows recent squared shocks and past volatility to influence current conditional variance.

To account for exogenous volatility shocks, we extend the conditional variance equation to include observable covariates:

$$h_t = \omega + \alpha_1 \epsilon_{t-1}^2 + \beta_1 h_{t-1} + \sum_{\ell} \gamma_\ell Z_{\ell,t} \tag{5}$$

where $Z_{\ell,t}$ are external drivers such as fuel price volatility or structural dummies for macro shocks.

Parameter estimation is performed via quasi-maximum likelihood estimation (QMLE), assuming conditional normal or Student-$t$ errors. The log-likelihood function is:

$$\mathcal{L} = -\frac{1}{2} \sum_{t=1}^{T} \left[ \log(2\pi) + \log(h_t) + \frac{\varepsilon_t^2}{h_t} \right] \tag{6}$$

Model comparison is based on the Akaike Information Criterion (AIC) and Bayesian Information Criterion (BIC), defined as:

$$\text{AIC} = 2k - 2\ln(\hat{L}), \quad \text{BIC} = k\ln(n) - 2\ln(\hat{L}) \tag{7}$$

where $k$ is the number of parameters, $\hat{L}$ is the maximized likelihood, and $n$ is the sample size. Lower values of AIC and BIC indicate better-fitting models, adjusted for complexity.

Model adequacy is verified using diagnostic tests. The Ljung–Box $Q$-statistic is applied to the standardized residuals to detect serial correlation:

$$Q = n(n+2) \sum_{k=1}^{h} \frac{\hat{\rho}_k^2}{n-k} \tag{8}$$

where $\hat{\rho}_k$ is the sample autocorrelation at lag $k$. Under the null of no autocorrelation, $Q \sim x_h^2$.

To test for remaining ARCH effects, we apply Engle’s ARCH–LM test. The test statistic is computed as:

$$\mathrm{LM} = T \cdot R^2 \sim \chi_q^2 \tag{9}$$

where $R^2$ is from the auxiliary regression of $\widehat{\mathcal{E}}_t^2$ on its own $q$ lags.

Once the preferred model is estimated, we define an anomaly index based on standardized residuals:

$$A_t = \frac{|\varepsilon_t|}{\sqrt{h_t}} \tag{10}$$

Large values of $A_t$ signal price realizations that significantly deviate from what fundamentals and volatility structure would predict. Observations with $A_t$ exceeding the 95th or 99th percentile thresholds are flagged as potential anomalies.

We also compute a moving sum of anomalies to capture clustering:

$$\Psi_t = \sum_{s=t-w}^{t+w} \mathbb{I}(A_s > \tau) \tag{11}$$

where $w$ defines the window width, $\tau$ is the anomaly threshold, and $\mathrm{I}(\cdot)$ is the indicator function.

To sum up, the empirical strategy involves estimating a series of competing models—including ARMAX–GARCH, SARIMAX, and baseline ARIMA specifications—and evaluating them using information criteria, residual diagnostics, and formal statistical tests. The final model will be selected based on its in-sample statistical performance, diagnostic adequacy, and its ability to parsimoniously capture key features of the data, such as autocorrelation, seasonality, and volatility clustering. This selected model will then form the basis for constructing standardized anomaly indicators to detect potential instances of strategic bidding behavior.

# 5 Empirical estimation and robustness check

The empirical estimation[1] began with a series of diagnostic and pre-estimation analyses to ensure that the dataset satisfied the basic requirements for time-series modeling. Pairwise correlation analysis among the main explanatory variables provided an initial assessment of the relationships between market fundamentals and potential multicollinearity problems. As reported in Appendix 3, the market-clearing price is highly and significantly correlated with international fuel-price indicators, particularly with the European natural-gas benchmark ($r = 0.7683$, $p <$

[1] All econometric estimations and statistical analyses in this study were performed using the Stata 17 software.

0.01) and the Rotterdam coal price ($r = 0.7536$, $p < 0.01$). A strong association also exists between the German wholesale electricity price and gas prices ($r = 0.8385$) as well as coal prices ($r = 0.7543$), reflecting the close coupling of European energy markets. By contrast, the domestic price ceiling and total available capacity exhibit negative correlations with price ($r = -0.0292$ and $-0.5293$, respectively), indicating that higher capacity levels and stricter regulatory ceilings are generally associated with lower market-clearing prices. Renewable output shows a small but positive correlation with both price and quantity, consistent with its role in smoothing short-term supply variation rather than driving major price movements.

Prior to estimating the ARMAX–GARCH model, the time-series properties of each variable were examined using the Augmented Dickey–Fuller (ADF) test with twenty-four hourly lags and a deterministic trend. Results reveal that the null of a unit root cannot be rejected for most variables in levels (see Appendix 4). Specifically, price ($Z = -2.631$, $p = 0.266$), EU gas ($Z = -2.262$, $p = 0.455$), EU electricity ($Z = -2.534$, $p = 0.311$), EU coal ($Z = -1.055$, $p = 0.936$), and ceiling ($Z \approx -3.0$, $p \approx 1.000$) exhibit strong persistence consistent with I(1) behavior. In contrast, renewables ($Z = -4.113$, $p = 0.006$) and capacity ($Z = -4.387$, $p = 0.002$) reject the unit-root null at the 1 percent level, suggesting weak-stationary tendencies in levels, while quantity lies near the 5 percent boundary ($Z = -3.392$, $p = 0.052$).

As the results of the unit-root tests indicate, most series—including the market-clearing price, traded quantity, and European fuel and electricity prices—exhibit unit-root behavior and are integrated of order one, I(1). In contrast, both the renewables share and system capacity variables reject the null of a unit root at the 1 percent significance level in levels, indicating that they are stationary around a deterministic trend, i.e., I(0). The policy ceiling variable remains non-stationary even after second differencing and is therefore treated as an exogenous, deterministic regulatory indicator rather than a stochastic process. Consequently, the empirical specification employs first-differenced variables for all I(1) series in the ARMAX mean equation, while retaining I(0) variables in levels. This specification ensures that the model satisfies the stationarity requirement, eliminates the risk of spurious regression, and enables consistent estimation of short-run dynamics while preserving the meaningful level effects of stationary explanatory variables such as renewables and capacity.

To model short-run price dynamics and volatility behavior, the analysis initially employed an ARMAX(1,1)–GARCH(1,1) specification with a Student-t distribution to capture the heavy-tailed innovations typical of electricity markets. However, this model failed to converge, likely due to the high-dimensional parameter space created by hourly dummy variables and multiple exogenous regressors. To ensure stable convergence, the model was re-estimated under a Gaussian quasi-maximum-likelihood (QMLE) framework with Bollerslev–Wooldridge robust standard errors, providing consistent and asymptotically valid inference even under non-normal errors (see Appendix 5).

Post-estimation diagnostics (Ljung–Box and ARCH-LM tests) on standardized residuals revealed significant short-run serial correlation, motivating the estimation of an extended ARMAX(2,1)–GARCH(1,1) model (see Appendix 6). While this specification improved residual behavior, the comparison of information criteria indicated no substantial gain in fit relative to the simpler ARMAX(1,1)–GARCH(1,1). Specifically, the ARMAX(1,1)–GARCH(1,1) achieved markedly lower AIC (48,559) and BIC (48,914) values than the ARMAX(2, 1)–GARCH(1, 1) (AIC = 323,719; BIC = 323,838), confirming that the additional autoregressive term did not enhance model parsimony (see Appendix 7). Diagnostic tests on the retained ARMAX(1,1)–GARCH(1,1) model show that, although residual autocorrelation and weak higher-order ARCH effects remain statistically significant, their explanatory power is negligible ($R^2 \approx 0.01$). Thus, the Gaussian QMLE ARMAX(1,1)–GARCH(1,1) specification is adopted as the final and most parsimonious model, effectively capturing both the mean-reversion dynamics and volatility clustering of hourly electricity prices in the Turkish day-ahead market.

The choice of the ARMAX(1,1)–GARCH(1,1) specification reflects a deliberate balance between model adequacy and parsimony. Although residual diagnostics indicate the presence of mild serial correlation and higher-order ARCH effects, additional experiments with higher-order ARMA and alternative GARCH specifications yielded only marginal improvements in fit and no meaningful gains in anomaly-detection performance. Given the surveillance-oriented objective of the analysis—namely, the identification and ranking of extreme deviations rather than full density forecasting—the remaining residual dependencies are unlikely to materially affect the detection of anomalous price behavior. Consistent with prior applications in electricity-market modeling, the ARMAX(1,1)–GARCH(1,1) framework therefore provides a transparent and interpretable benchmark that captures the dominant mean and volatility dynamics without unnecessary complexity.

## 5.1 Anomaly detection and temporal patterns

Standardized residuals from the ARMAX–GARCH model were used to construct *anomaly scores*, defined as the normalized deviations of observed prices from model-implied conditional means. The upper 99th percentile of these standardized residuals was employed as a high-confidence threshold for detecting extreme observations potentially associated with strategic bidding or market manipulation. Fig. 2 displays the distribution of standardized residuals over time, where red points denote hourly prices exceeding this 99th-percentile anomaly threshold. Distinct bursts of anomalies are visible during 2019–2022, followed by relatively quieter periods in 2023–2025.

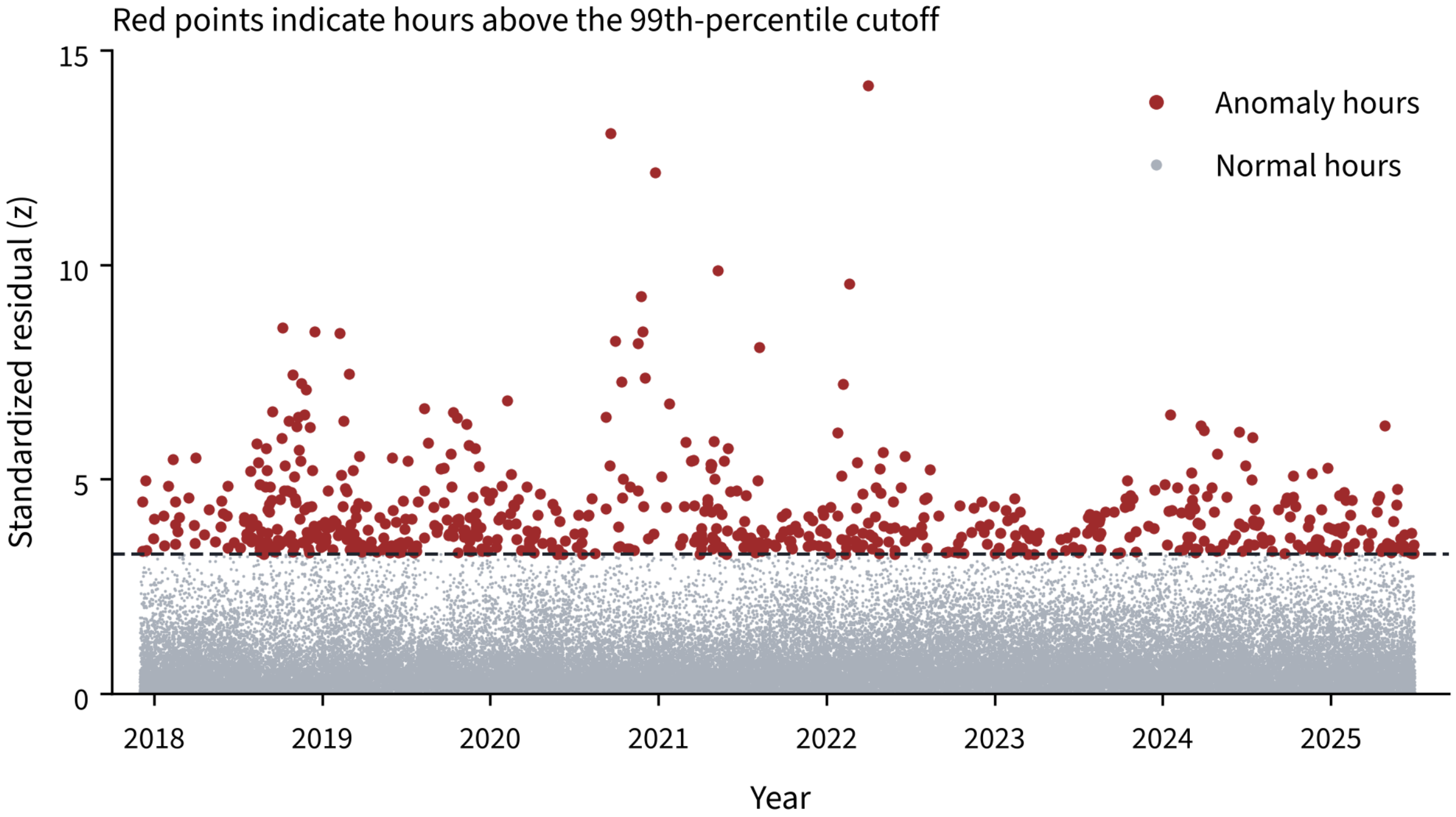

**Fig. 2.** Anomaly scores in the Turkish day-ahead market.

To examine cyclical regularities, the frequency of anomalies was aggregated by month and plotted in Fig. 3. The graph reveals marked seasonality in anomaly occurrence, with pronounced clustering around specific months—most notably during winter and mid-summer peaks—consistent with expected market stress during periods of high demand or constrained capacity.

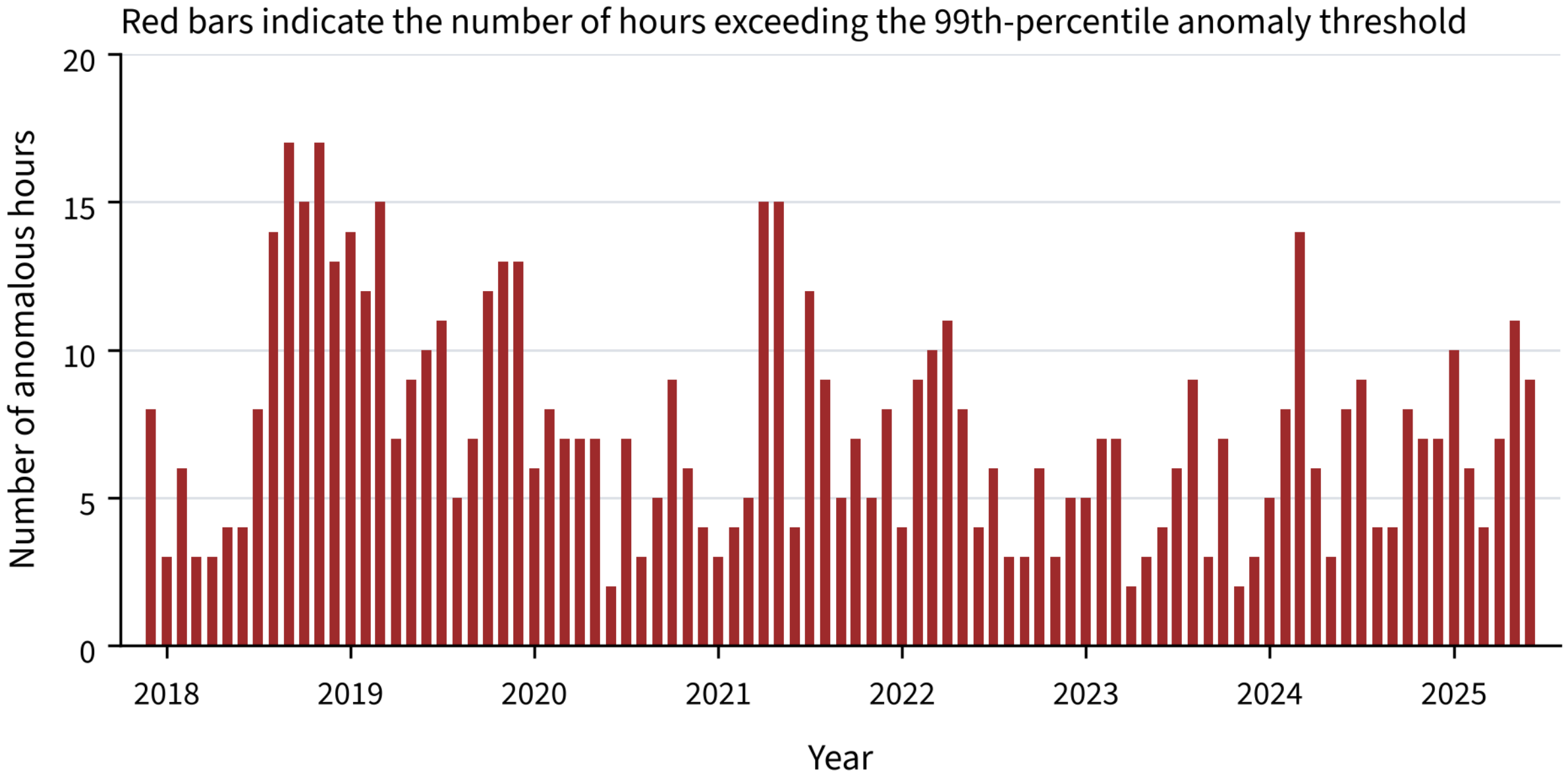

**Fig. 3.** Monthly frequency of anomalies in the Turkish day-ahead market.

## 5.2 Intraday and weekly anomaly concentration

To further identify systematic temporal structures in anomaly behavior, anomaly frequencies were aggregated by both day-of-week and hour of day. Fig. 4 presents a heatmap of anomaly intensity across this two-dimensional grid, where darker shades represent higher anomaly shares. The visualization indicates that the majority of anomalies are concentrated during early-morning hours (around 06:00–08:00) on weekends, particularly Sundays, reflecting possible bidding irregularities during low-liquidity off-peak trading hours.

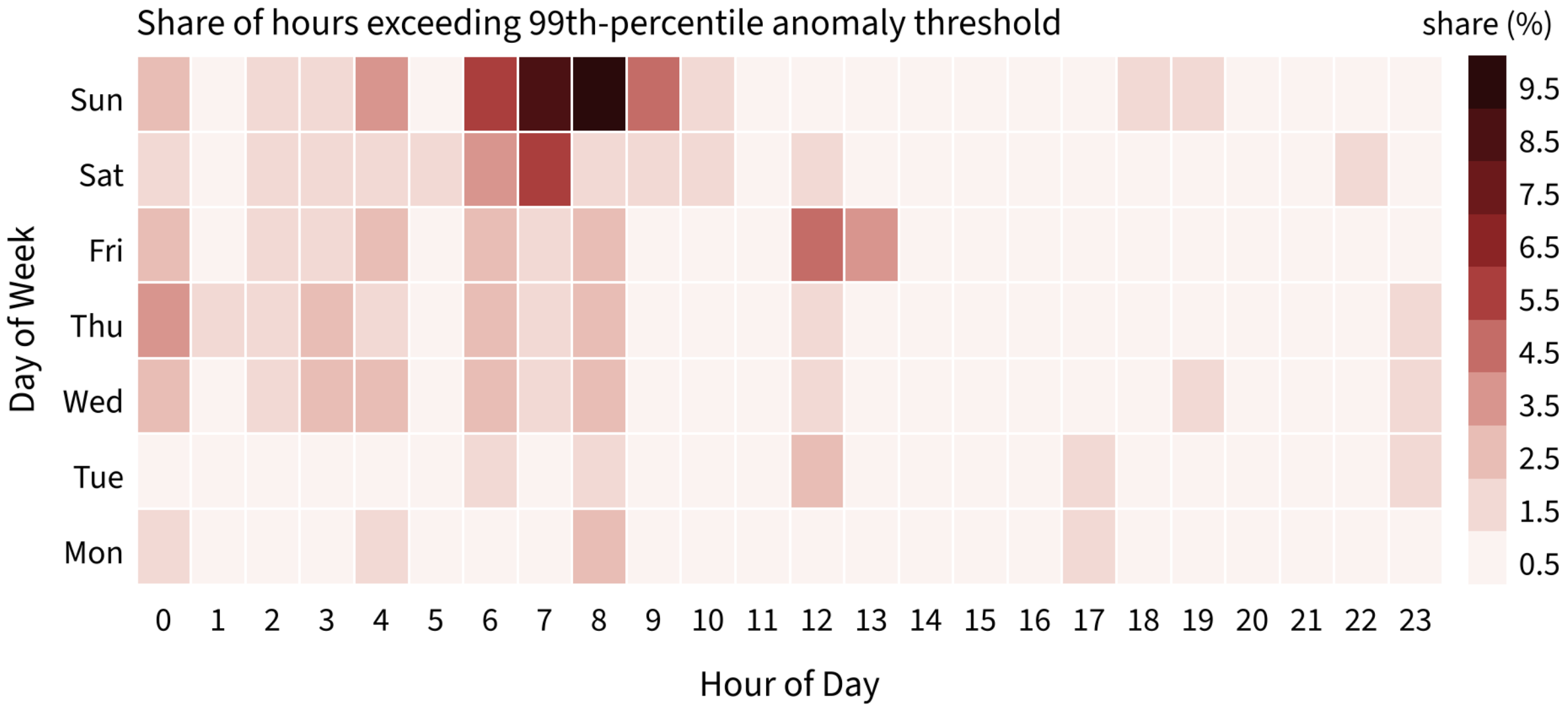

**Fig. 4.** Anomalies by day-of-week and hour.

Fig. 5 ranks the *top ten* day-hour combinations with the highest anomaly shares. The Wilson (binomial) confidence intervals were calculated for each cell to quantify the statistical uncertainty surrounding the estimated rates. Consistent with the heatmap, the most pronounced anomaly clusters occur between 06:00 and 08:00 on Sundays, followed by Saturday-morning and Friday-noon intervals, corroborating the presence of predictable, time-specific distortions in bidding behavior.

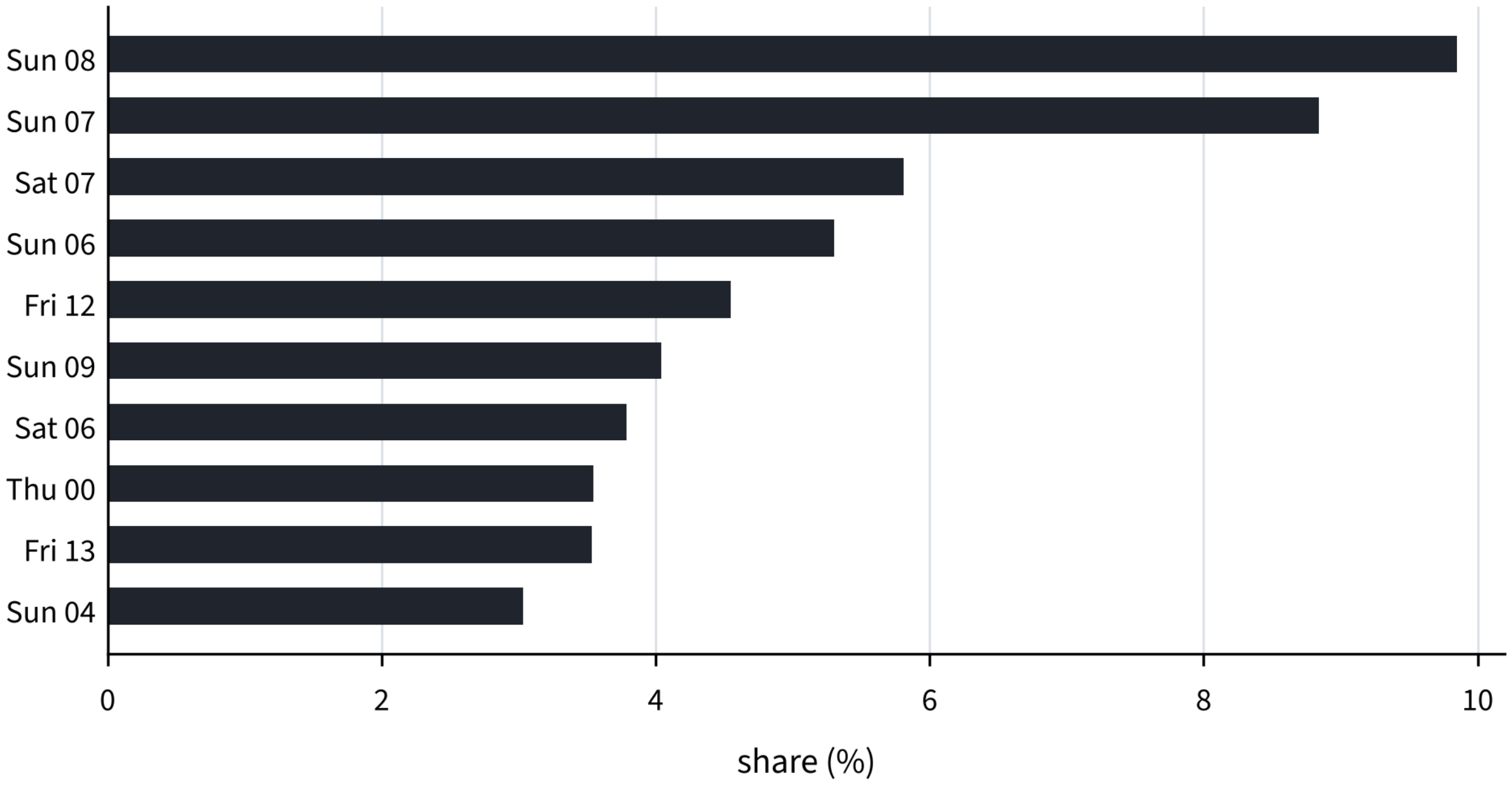

**Fig. 5.** Top 10 DOW × Hour anomaly shares.

## 5.3 Model validation and robustness

To verify that the detection of anomalous price behavior is not sensitive to the treatment of hourly seasonality, a seasonal ARIMAX (SARIMAX) model was estimated as a mean-dynamics benchmark. The specification ARIMA(1,0,1)(1,0,1)[24] incorporates the same set of exogenous regressors—lagged fundamentals (quantity, European gas, electricity, and coal prices) and level controls (renewables, capacity, COVID-19, Russia–Ukraine war, and the price ceiling)—while capturing 24-h cyclical dependence through seasonal autoregressive and moving-average terms rather than fixed hourly dummies.

The model converged successfully (log-likelihood = −51,820.9). The estimated short-run and seasonal dynamics are consistent with pronounced intraday persistence in price formation (see Appendix 8), although the precision of individual parameters varies across components. However, since SARIMAX does not model conditional heteroskedasticity, it cannot capture volatility clustering or quantify manipulation likelihood based on abnormal variance behavior. Therefore, the ARMAX–GARCH(1,1) framework remains the primary model for identifying and ranking potential manipulation events, while the SARIMAX benchmark serves as a validation of robustness in mean dynamics.

## 5.4 Marginal effects and temporal patterns of anomalies

Building on the estimated ARMAX–GARCH(1,1) model, post-estimation marginal analyses were conducted to identify how the likelihood of anomalous price outcomes evolves across intraday and weekly dimensions. Using the fitted model and estimation sample, predicted probabilities were computed for each hour of the day and each day of the week, together with 95% confidence intervals.

The results (Figs. 6 and 7) reveal clear temporal regularities in anomaly formation. The intraday profile shows concentrated spikes during early morning and mid-morning hours—periods often associated with thin liquidity and pre-dispatch strategic positioning. In contrast, the day-of-week profile displays a steady increase in anomaly probability toward the weekend, consistent with patterns of relaxed operational constraints and market anticipation effects observed in other competitive power markets.

Overall, these predictive margins demonstrate that irregular bidding and price deviations are not randomly distributed but systematically aligned with specific temporal cycles, reinforcing the interpretation that behavioral and institutional factors jointly shape short-term market distortions in Turkiye’s day-ahead electricity market.

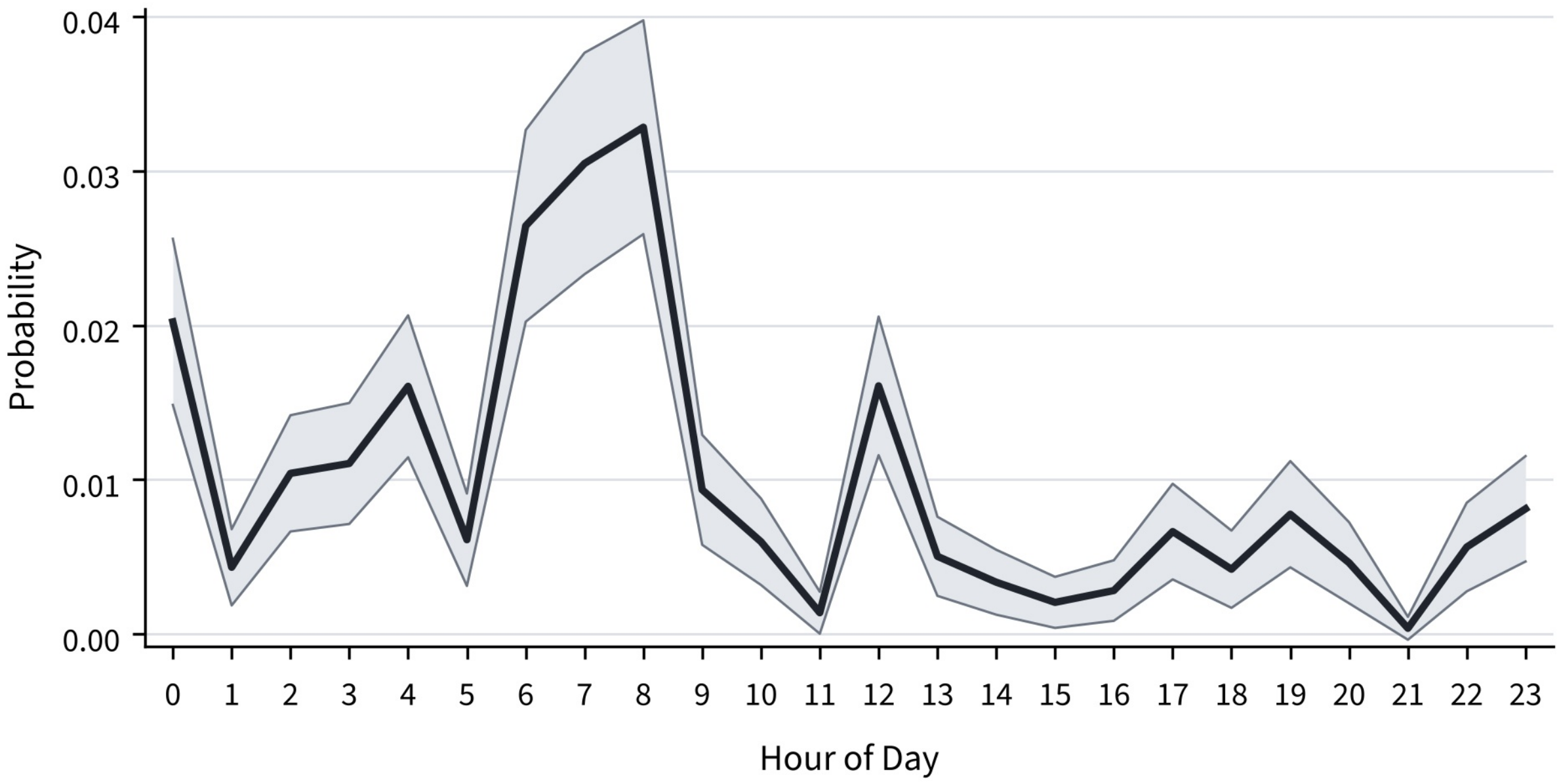

**Fig. 6.** Predicted Probability of Anomalous Price Behavior by Hour of the Day.

Notes: Shaded areas represent 95% confidence intervals based on marginal effects from the ARMAX–GARCH(1, 1) model. Intraday variation indicates heightened anomaly likelihood during early morning and pre-noon trading hours.

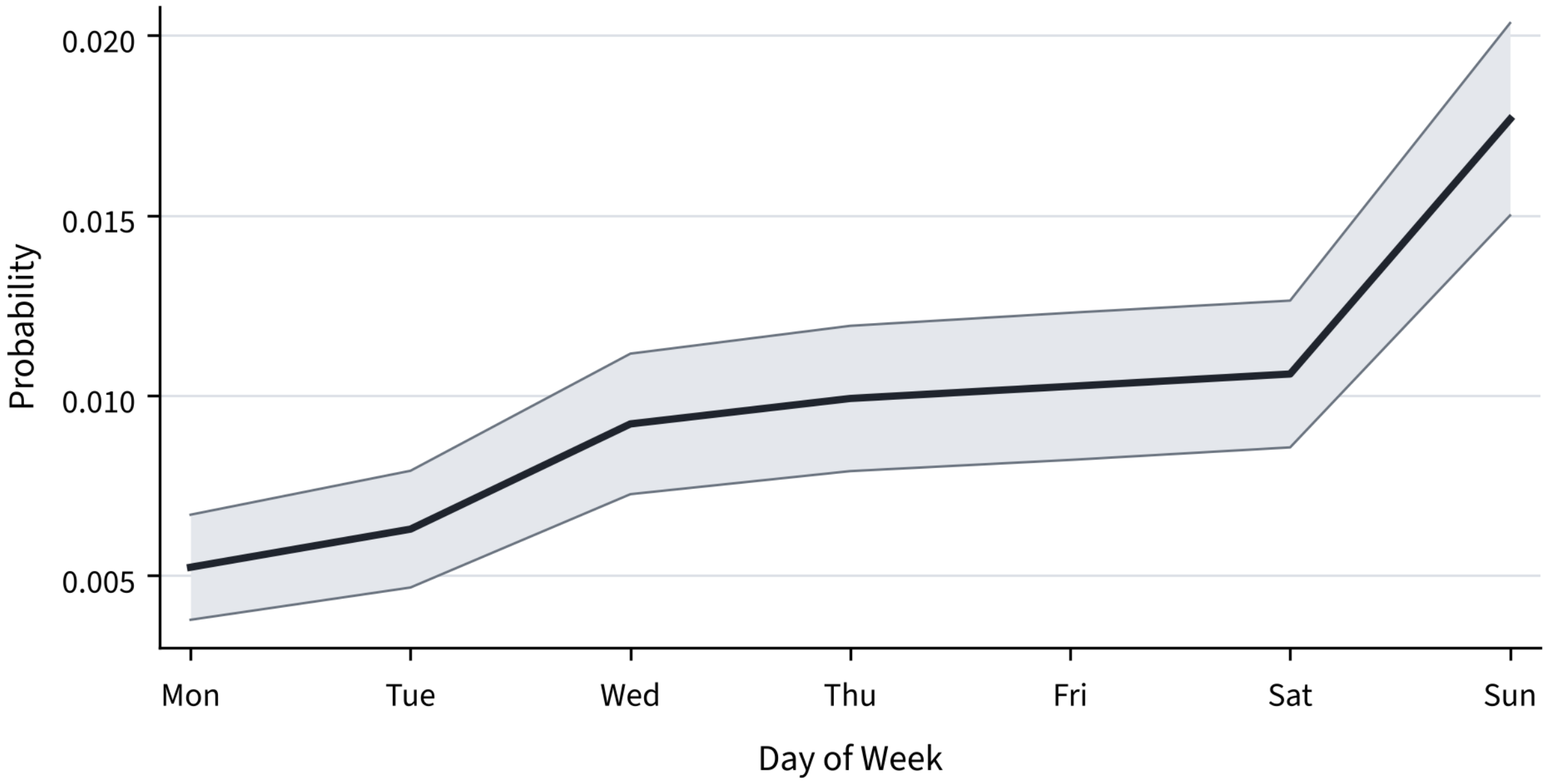

**Fig. 7.** Predicted Probability of Anomalous Price Behavior by Day of the Week.

Notes: Shaded areas represent 95% confidence intervals. Probabilities are lowest at the beginning of the week and increase steadily toward the weekend, suggesting a systematic weekly pattern in market anomalies.

Following the baseline analysis, two complementary tests were conducted to assess the temporal persistence and robustness of the detected anomalies. First, a temporal persistence test introduced a 1-h lag of the anomaly indicator (L1.anomaly_flag) into the logit specification to evaluate whether irregular price behavior tends to cluster over time. As illustrated in Fig. 8, the predicted probability of an anomaly increases following a prior irregular event, suggesting short-term self-dependence in market anomalies, albeit with considerable uncertainty due to their low frequency.

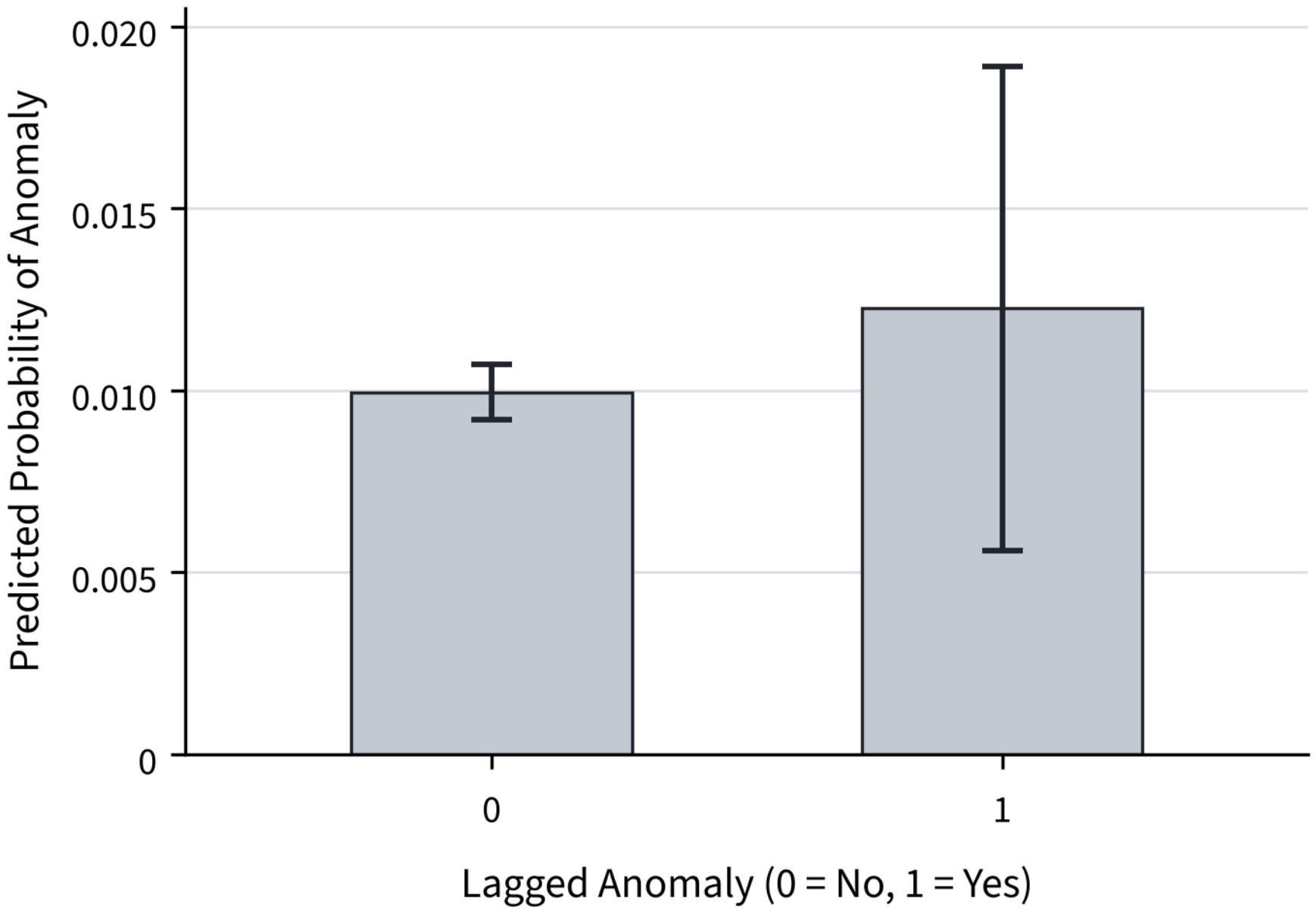

**Fig. 8.** Effect of a lagged anomaly on current probability.

Second, robustness checks were implemented to assess whether the anomaly-detection results are sensitive to modeling assumptions. Alternative anomaly thresholds—set at the 95th, 97.5th, and 99th percentiles of standardized residuals—were explored to gauge sensitivity to the definition of extreme deviations. For the main robustness table, the analysis focuses on the 99th-percentile specification and compares logit versus probit link functions, and ‘baseline’ versus ‘with controls’ specifications, all estimated on an identical sample (Table 1). In this comparison, model fit is higher in the specifications that include controls and remains broadly similar across link functions, indicating that the core anomaly patterns are not mechanically tied to a particular link choice within the 99th-percentile definition.

**Table 1.** Robustness Checks: Logit vs Probit Models (99th Percentile).

| Model | Specification | N | Log Likelihood | LR $\chi^2$ |
| --- | --- | --- | --- | --- |
| Logit | Baseline | 66,454 | −1.21e+04 | 1.03e+03 |
| Logit | With controls | 66,454 | −7.13e+03 | 2.11e+03 |
| Probit | With controls | 66,454 | −3.43e+03 | 2.28e+03 |

### 5.5 Pseudo out-of-sample validation

To assess whether the anomaly-detection framework retains its monitoring relevance beyond the estimation sample, we implement a pseudo out-of-sample (OOS) validation based on a fixed hold-out period. Specifically, the most recent 18 months of the sample (January 2024–June 2025) are excluded from model estimation and treated as an evaluation window. The ARMAX–GARCH model is estimated exclusively on the earlier in-sample period, and standardized residuals are generated for the hold-out observations using the fixed in-sample parameters and the same 99th-percentile anomaly threshold.

This exercise does not involve rolling re-estimation or forecast updating; rather, it represents a conservative stress test of temporal stability. The objective is to examine whether the structural patterns identified in-sample—such as concentration of anomalies in specific hours and days—remain visible when the model is applied to new, unseen data.

Table 2 summarizes the comparison between in-sample and hold-out anomaly frequencies across day-of-week and hour-of-day cells. Two key results emerge. First, the overall anomaly incidence in the hold-out period remains of comparable magnitude to the in-sample benchmark, indicating that the framework does not mechanically overfit earlier observations. Second, the cross-sectional structure of anomalies is largely preserved: anomalous prices continue to cluster during low-liquidity early-morning hours and on weekends, mirroring the in-sample distribution.

**Table 2.** Robustness Checks: Logit vs Probit Models (99th Percentile).

| Dimension | In-sample anomaly share | Hold-out anomaly share |
|---|:---:|:---:|
| Weekdays (avg.) | 0.0080 | 0.0079 |
| Weekends (avg.) | 0.0149 | 0.0150 |
| Early-morning hours (00:00–07:00) | 0.0163 | 0.0124 |
| Daytime hours (08:00–18:00) | 0.0075 | 0.0111 |
| Evening hours (19:00–23:00) | 0.0055 | 0.0033 |

These findings suggest that the anomaly-detection framework captures persistent market regularities rather than transitory noise. While the exercise stops short of a full rolling forecast evaluation, it provides evidence that the model’s anomaly signals are not confined to the estimation window and remain informative for prospective market monitoring.

## 5.6 Identification and ranking of the most pronounced anomalies

The previous sections documented systematic deviations of hourly day-ahead market prices from model-implied benchmarks. Building on these results, this section focuses on identifying the most pronounced individual anomalies in order to better characterize the circumstances under which abnormal price behavior occurred. The objective is to highlight specific hours during which observed prices exhibited the largest departures from model-based expectations, thereby providing a transparent empirical basis for subsequent examination of potential strategic or non-competitive conduct.

The ranking of anomalies was based on the residuals generated by the preferred ARMAX–GARCH model. Each observation was first evaluated by the difference between the observed market price and the price predicted by the model. To ensure that the analysis captured only economically meaningful deviations, all observations with absolute price differences smaller than 1000 Turkish lira (June 2025 prices) per megawatt-hour were excluded. This procedure ensured that both economic and statistical importance were considered when determining which hours represented the most abnormal market outcomes.

Appendix 9 reports the final set of 237 hourly anomalies retained after filtering out economically trivial deviations. The list is sorted with the most recent observations at the top and shows, for each entry, the calendar date, the hour interval, the standardized residual indicating the size of the deviation from the model-implied price, and the observation’s rank among all retained anomalies, where rank 1 denotes the largest standardized deviation. This list provides a transparent summary of the hours in which price formation deviated most sharply from model expectations and serves as a reference for targeted case-level examination. In this way, the section bridges the model-based detection of anomalies with potential real-world explanations related to market behavior, operational conditions, or regulatory interventions.

# 6 Interpretation and implications of the results

The ARMAX–GARCH results indicate that price anomalies in Turkiye’s day-ahead electricity market are not random outliers but follow systematic patterns. The model flagged numerous instances of price spikes unexplained by fundamentals, and these anomalies cluster in specific time periods rather than randomly in time. In particular, we observe elevated anomaly incidence during low-liquidity hours (especially early mornings) and toward the end of the week, as well as spikes associated with major external shocks like the COVID-19 pandemic. This non-random distribution of residual price spikes suggests that these events are systematically associated with specific market conditions rather than arising from purely random market noise. While such patterns are consistent with strategic bidding behavior, the absence of firm-level bidding data implies that this interpretation remains indicative rather than definitive.

One clear pattern is the concentration of anomalies in pre-dawn and morning hours. During off-peak periods, demand is low and fewer generators are needed, increasing the ability of a single supplier to influence price. Indeed, anomalies peak around 06:00–08:00, notably on Sunday mornings, when liquidity is thinnest. In such conditions, even modest withholding of capacity or above-cost offers can sharply elevate the market-clearing price. Our findings echo evidence that Turkish generators have withheld output to drive up prices in the past and align with international observations that suppliers exploit tight conditions or reduced competition to exercise market power. Similarly, anomaly probabilities rise steadily through the week, peaking on weekends. This weekly pattern likely reflects structural factors (e.g. maintenance schedules or lower weekday oversight) and strategic timing, wherein firms place aggressive bids when the system is least constrained. This consistent timing provides a strong statistical signal of systematic deviations from competitive benchmarks, as a purely competitive market would be unlikely to generate persistent anomalies concentrated at specific hours or days. However, without access to firm-level bidding data, these patterns should be interpreted as suggestive of potential strategic behavior rather than direct evidence of intent.

Extraordinary events and market stress also amplify anomaly occurrence. The model detected significantly more frequent anomalies during the COVID-19 lockdown months and, to a lesser degree, during the initial phase of the 2022 Russia–Ukraine war. Even though our specification accounts for demand and fuel-price swings, the pandemic period saw an unexplained surplus of price spikes. This suggests that heightened uncertainty and volatility during crisis periods coincide with an increased incidence of anomalous pricing outcomes. While such conditions may facilitate strategic bidding incentives, alternative explanations—such as unobserved operational constraints or behavioral responses beyond measured fundamentals—cannot be ruled out. Likewise, the turmoil in European fuel markets following the war’s outbreak corresponded with a jump in anomaly flags. These patterns are consistent with the idea that extreme conditions—when fundamentals are in flux and oversight is challenged—provide fertile ground for strategic bidding. Past research shows volatility clustering and heavy-tailed price movements often accompany such crises. This aligns with the “inverse leverage effect” in commodity markets, where volatility rises more after positive price shocks (Chen and Mu, 2020). Our evidence indicates that some of those extreme movements were indeed anomalous rather than simply equilibrium outcomes. Notably, anomalies were most prevalent in 2019–2022, a turbulent period, and subsided in 2023–2025 as the market stabilized and emergency measures (like expanded price ceilings) curtailed the worst price spikes. As stability returned, the scope for blatant price manipulation appears to have narrowed.

Overall, the evidence points to systematic pricing patterns that are statistically consistent with the presence of abnormal price behavior under certain market conditions. While these patterns align with mechanisms often associated with market power or strategic bidding, the analysis does not permit direct attribution of intent or identification of specific market participants. The observed clustering of anomalies at specific times indicates that abnormal price realizations are not randomly distributed, but rather recur under similar temporal conditions. We also find short-term persistence, whereby an anomalous price in 1 h is associated with a higher probability of an anomaly in the subsequent hour. Such persistence suggests that once an abnormal price outcome emerges, similar deviations may follow in nearby intervals. These statistical regularities are consistent with patterns documented in other electricity markets, but should be interpreted as descriptive signals rather than direct evidence of coordinated or manipulative conduct. Our results suggest a similar dynamic on a smaller scale in Turkiye’s market: strategic bidding episodes sometimes span multiple hours, underlining the need for regulators to monitor not just isolated price spikes but also strings of anomalies that may indicate ongoing manipulative strategies.

A key practical implication is that stronger competition and supply flexibility can mitigate such anomalies. Our results show that hours with abundant generation capacity online and high renewable output have significantly lower odds of anomalous pricing. In essence, a well-supplied market leaves less room for price abuse. This finding reinforces the importance of policies that bolster supply during vulnerable periods – for instance, encouraging more generators or demand response to be available in the early morning – to dilute any single actor’s market power. Moreover, the anomaly patterns identified here provide regulators with a roadmap for targeted surveillance. Rather than treating all hours equally, oversight efforts can focus on off-peak, weekend, and crisis periods where manipulation risk is highest. An integrated monitoring approach would combine traditional structural measures of market power with anomaly signals from econometric models. By flagging statistically anomalous price outcomes that fundamental factors cannot explain, the ARMAX–GARCH framework can serve as an early-warning system for potential manipulation. This approach aligns with recommendations to blend behavioral screens with conventional metrics in market monitoring, and it can help enforcement agencies prioritize investigations.

Although our analysis centers on Turkiye, the insights extend to other electricity markets. Many markets in Europe, North America, and Latin America operate similar day-ahead auctions and have encountered comparable issues with strategic bidding. The patterns documented here – price anomalies clustering in low-demand periods or amid system stress – have parallels elsewhere. Studies of Ireland’s electricity market, for instance, suggest capacity withholding around certain peak periods when new market rules were introduced, and Colombia’s experience showed bidding above competitive levels until regulatory reforms enhanced competition. Likewise, investigations into the California and Midwest US markets uncovered that price spikes often reflected intentional supply constraints rather than genuine scarcity. Our case study thus provides a template for detecting and interpreting such behavior broadly. It underlines how even well-regulated markets can exhibit pockets of market power abuse, especially if a few firms dominate during off-peak times or unusual events. Applying similar detection frameworks can help other jurisdictions better flag suspicious price patterns and reinforce their market integrity. In sum, the Turkish evidence contributes to a growing body of knowledge confirming that electricity markets require continuous vigilance: predictable vulnerabilities can be identified and addressed to mitigate the risk of strategic manipulation.

# 7 Conclusion

The analysis presented in this paper provides empirical evidence that electricity price anomalies in Turkiye’s day-ahead market are not random fluctuations but reflect systematic patterns that coincide with specific temporal and structural conditions. By developing and applying an integrated ARMAX–GARCH framework, this study captured both the fundamental determinants of hourly market prices and the conditional volatility dynamics that characterize electricity markets. The results reveal that anomalous price behavior tends to cluster during early-morning and weekend hours, periods marked by thin liquidity and limited competition, and that these deviations frequently coincide with episodes of market stress such as the COVID-19 pandemic and the 2022 Russia–Ukraine war.

The identification of repeated and temporally structured anomalies supports the interpretation that market outcomes are intermittently influenced by factors not fully captured by observable fundamentals, echoing earlier cross-country evidence that liberalization and reform phases can alter price–cost margins and volatility persistence (Erdogdu, 2011). These patterns are consistent with strategic bidding practices—such as capacity withholding or opportunistic price setting—although the absence of bidder-level data precludes definitive causal attribution. Moreover, the analysis confirms that greater system capacity and higher renewable output reduce the likelihood of anomalous prices, underscoring the stabilizing role of supply adequacy and diversification.

These findings advance the field in several important ways. First, they extend the econometric literature on commodity-market volatility by operationalizing an anomaly-detection mechanism within a GARCH framework that explicitly distinguishes fundamental-driven from manipulation-driven price movements. This methodological integration enriches the empirical toolkit for studying energy and other commodity markets, where non-linear volatility, heavy tails, and regime shifts are pervasive features (Bollerslev, 1986; Che;̧ć et al., 2025; Engle, 1982). Second, the study demonstrates that econometric models can serve as effective early-warning instruments for regulatory oversight, bridging the gap between statistical detection and policy application. By identifying statistically significant deviations from model-implied fundamentals, regulators and market operators can prioritize investigation and enforcement more efficiently, aligning with calls for data-driven market monitoring frameworks (Graf et al., 2021). Third, the Turkish experience provides a unique empirical setting for examining how emerging markets, undergoing rapid liberalization and integration with international energy systems, exhibit distinct patterns of volatility transmission and strategic behavior. In this respect, the paper contributes to ongoing discussions about the organization and regulation of commodity markets under conditions of high uncertainty and increasing renewable penetration, a central theme in contemporary research on energy market design (Mayer and Trück, 2018; Suarez, 2022).

From a practical standpoint, the framework developed here has direct implications for policy and market surveillance. The detection of recurrent anomaly clusters at predictable times of the week and day suggests that oversight should not treat all trading hours as equally risky. Targeting low-liquidity windows and high-volatility episodes can make regulatory monitoring more efficient and less intrusive, particularly when combined with structural indices such as the Residual Supply Index or capacity concentration metrics. Moreover, the negative association between anomalies and renewable generation highlights the potential of renewables not only as a decarbonization tool but also as a stabilizing influence that dilutes market power. Encouraging flexible renewable integration and demand-response mechanisms could thus yield both environmental and competitive benefits. The study also emphasizes that policy instruments like price ceilings, while limiting extreme outcomes, may not eliminate incentives for supra-competitive bidding; only enhanced transparency and continuous econometric surveillance can address deeper behavioral distortions. These insights resonate with broader developments in commodity-market research, where sophisticated risk modeling and real-time analytics increasingly inform both trading strategies and regulatory policy.

Nevertheless, several limitations warrant acknowledgment. The analysis, while based on an extensive dataset, remains constrained by the availability and granularity of bidding data. Since the study relies on aggregate matched quantities rather than firm-level submissions, it cannot directly attribute anomalies to specific participants or strategies. Moreover, the ARMAX–GARCH model, though powerful in capturing conditional variance, assumes a stable functional relationship between prices and fundamentals; structural breaks or non-linear strategic interactions may still elude detection. Another limitation concerns the external validity of the findings: Turkiye’s market exhibits regulatory and operational features—such as uniform pricing and strict bid formats—that may differ from nodal or capacity-market systems elsewhere. Finally, the anomaly thresholds, though statistically grounded, involve judgment in selecting percentile cut-offs that balance sensitivity and specificity. Future work could address these issues through richer micro-data, alternative modeling frameworks, and cross-market comparisons.

Building on these limitations, future research could proceed in several directions. First, integrating firm-level bidding data would enable explicit identification of behavioral drivers behind anomalies, such as coordinated withholding or correlated rebidding patterns. Second, combining the econometric approach with network-based or machine-learning methods could enhance detection accuracy by capturing non-linear dependencies and strategic interactions beyond the scope of linear volatility models (Tiwari et al., 2022). Third, comparative studies across different regional or product markets—such as natural gas, coal, or emissions trading—would clarify whether the temporal clustering of anomalies is a universal feature of energy markets or specific to electricity’s physical constraints. Finally, future work might explore the dynamic links between policy changes (e.g., renewable incentives, capacity-market reforms) and shifts in anomaly incidence, thereby connecting econometric diagnostics with institutional design.

In conclusion, this study demonstrates that quantitative anomaly detection based on ARMAX–GARCH modeling can illuminate hidden dimensions of market behavior that traditional structural indices overlook. By uncovering temporal and structural regularities in Turkiye’s day-ahead electricity prices, the analysis provides a replicable template for monitoring commodity markets where volatility and statistically abnormal price behavior coexist, without requiring direct identification of strategic intent. The integration of econometric precision with regulatory relevance not only strengthens empirical understanding of price dynamics but also supports the broader goal of ensuring transparency, efficiency, and integrity in liberalized energy systems. In an era of heightened uncertainty and accelerating energy transition, the capacity to distinguish genuine scarcity from strategic manipulation is indispensable. The evidence presented here confirms that rigorous empirical analysis—grounded in econometric modeling and informed by institutional context—can play a decisive role in safeguarding competitive and sustainable commodity markets.

## Declarations

**Author note.** At the time of writing, Erkan Erdoğdu has served at the Energy Market Regulatory Authority (EPDK) of Turkiye for over 20 years, where he currently holds the position of Head of Group. The author received his doctorate degree from Cambridge University and was given the title of “Associate Professor” in the field of economics by the Turkish Interuniversity Council. The opinions, findings, and conclusions presented herein are solely those of the author, and should be regarded as the product of his own intellectual journey; they do not reflect, nor claim to represent, the views of any institution with which he is affiliated.

**Declaration of generative AI and AI-assisted technologies in the writing process.** The author declares that no generative AI tools or AI-assisted technologies were employed in the research, drafting, writing, or editing of this manuscript. All content was generated through the independent work of the author, and responsibility for the originality, accuracy, and integrity of the manuscript remains solely with the author.

**Declaration of competing interest.** The author declares that he has no known competing financial interests or personal relationships that could have appeared to influence the work reported in this paper.

**Acknowledgment.** The author gratefully acknowledges the anonymous reviewer for the careful reading of the manuscript and for the insightful, rigorous, and constructive comments provided throughout the review process. The reviewer’s thoughtful critiques and detailed suggestions have substantially improved the clarity, coherence, and overall quality of the analysis, and have helped sharpen both the empirical exposition and the interpretative balance of the paper. The author sincerely appreciates the time, expertise, and intellectual generosity invested in this evaluation. While the manuscript has benefited considerably from these contributions, any remaining errors or omissions are the sole responsibility of the author.

**Data availability.** I have shared my data/code as online supplementary material.

# Appendices

## Appendix 1. Evolution of the Price Ceiling in the Turkish Day-Ahead Electricity Market (TL)

| Date | Nominal Price Ceiling | Consumer Price Index (2003 = 100) | Real Price Ceiling (June 2025 Prices) |
| --- | ---: | ---: | ---: |
| 01.12.2017 | 2000.00 | 327.41 | 18,589.72 |
| 01.01.2020 | 600.00 | 446.45 | 4089.90 |
| 01.04.2020 | 2000.00 | 454.43 | 13,393.61 |
| 01.11.2020 | 566.00 | 498.58 | 3454.75 |
| 01.12.2020 | 572.00 | 504.81 | 3448.28 |
| 01.03.2021 | 569.00 | 523.53 | 3307.54 |
| 01.04.2021 | 567.00 | 532.32 | 3241.49 |
| 01.05.2021 | 578.00 | 537.05 | 3275.28 |

| Date | Nominal Price Ceiling | Consumer Price Index (2003 = 100) | Real Price Ceiling (June 2025 Prices) |
| --- | ---: | ---: | ---: |
| 01.06.2021 | 595.00 | 547.48 | 3307.38 |
| 01.07.2021 | 617.00 | 557.36 | 3368.87 |
| 01.08.2021 | 636.00 | 563.60 | 3434.16 |
| 01.09.2021 | 674.00 | 570.66 | 3594.32 |
| 01.10.2021 | 718.00 | 584.32 | 3739.46 |
| 16.10.2021 | 1078.00 | 584.32 | 5614.39 |
| 01.11.2021 | 1131.00 | 604.84 | 5690.58 |
| 01.12.2021 | 1217.00 | 686.95 | 5391.38 |
| 01.01.2022 | 1345.00 | 763.23 | 5362.92 |
| 01.02.2022 | 1524.00 | 799.93 | 5797.86 |
| 01.03.2022 | 1745.00 | 843.64 | 6294.67 |
| 01.04.2022 | 2500.00 | 904.79 | 8408.66 |
| 20.05.2022 | 2750.00 | 931.76 | 8981.80 |
| 01.06.2022 | 3200.00 | 977.90 | 9958.42 |
| 01.07.2022 | 3750.00 | 1001.03 | 11,400.37 |
| 01.08.2022 | 4000.00 | 1015.65 | 11,985.35 |
| 01.09.2022 | 4800.00 | 1046.89 | 13,953.24 |
| 01.01.2023 | 4200.00 | 1203.48 | 10,620.51 |
| 01.02.2023 | 3650.00 | 1241.33 | 8948.30 |
| 28.02.2023 | 3050.00 | 1241.33 | 7477.34 |
| 01.04.2023 | 2600.00 | 1300.04 | 6086.27 |
| 04.07.2023 | 2700.00 | 1479.84 | 5552.44 |
| 01.07.2024 | 3000.00 | 2394.10 | 3813.41 |
| 05.04.2025 | 3400.00 | 3043.23 | 3400.00 |

## Appendix 2. Descriptive Statistics of Key Variables (Hourly Data, 2017–2025)

| Variable | Mean | SD | Min | P25 | Median | P75 | Max | Unit |
|---|---|---|---|---|---|---|---|---|
| Market clearing price (*price*) | 3.366 | 2.484 | 0.000 | 1.945 | 2.414 | 3.806 | 14.361 | 1000 TL/MWh (June 2025 prices) |
| Matched bid/offer quantity (*quantity*) | 21.212 | 4.503 | 9.640 | 17.823 | 21.166 | 24.252 | 36.934 | GWh |
| Renewable output (*renewables*) | 13.247 | 4.058 | 2.128 | 10.247 | 13.210 | 16.149 | 27.386 | GWh |
| Natural gas price (*eu_gas*) | 42.719 | 43.667 | 3.510 | 17.375 | 28.300 | 45.552 | 339.195 | EUR/MWh |
| European electricity price (*eu_elec*) | 87.829 | 90.858 | −316.4 | 36.600 | 57.420 | 106.720 | 867.850 | EUR/MWh |
| Coal price (*eu_coal*) | 120.200 | 78.540 | 38.450 | 67.550 | 101.000 | 124.550 | 439.000 | USD/tonne |
| Price ceiling (*ceiling*) | 9.171 | 5.492 | 3.088 | 3.720 | 6.264 | 14.381 | 19.133 | 1000 TL/MWh (June 2025 prices) |
| Total capacity (*capacity*) | 30.625 | 5.116 | 10.444 | 27.331 | 30.773 | 33.925 | 49.452 | GWh |

## Appendix 3. Pairwise Correlations among Key Variables (significant at $p < 0.05$)

| Variable | Price | Quantity | Renewables | EU Gas | EU Elec | EU Coal | Ceiling | Capacity |
|---|---|---|---|---|---|---|---|---|
| Price | 1.0000 | 0.1463* | 0.0160* | 0.7683* | 0.6938* | 0.7536* | −0.0292* | −0.5293* |
| Quantity | | 1.0000 | 0.3694* | 0.0676* | 0.1638* | 0.0682* | −0.6302* | 0.3027* |
| Renewables | | | 1.0000 | −0.0171* | 0.0857* | 0.0842* | −0.2214* | 0.1993* |
| EU Gas | | | | 1.0000 | 0.8385* | 0.9096* | −0.0600* | −0.4844* |
| EU Elec | | | | | 1.0000 | 0.7543* | −0.1016* | −0.4251* |
| EU Coal | | | | | | 1.0000 | −0.0676* | −0.4776* |
| Ceiling | | | | | | | 1.0000 | −0.0631* |
| Capacity | | | | | | | | 1.0000 |

**Notes.** Values marked with * indicate significance at the 5% level ($p < 0.05$). All variables are expressed in natural units: price (TRY/MWh), quantity (MWh), renewables (% of total generation), European gas (€/MWh, TTF), European electricity (€/MWh, German hub), European coal (€/tonne, Rotterdam), ceiling (TRY/MWh, regulatory cap), and capacity (MW). The matrix shows that market-clearing price exhibits strong positive correlations with international fuel prices (especially EU gas and coal), while capacity and the regulatory ceiling are negatively associated with price, consistent with supply-side moderating effects.

## Appendix 4. Stationarity Diagnostics

| Variable | Level Z(t) | p value | 1 % CV | 5 % CV | 10 % CV | Stationarity (Level) | First Diff Z(t) | p value | Stationarity (Δ) | Order of Integration |
|---|---|---|---|---|---|---|---|---|---|---|
| Price | −2.631 | 0.266 | −3.960 | −3.410 | −3.120 | Non-stationary | −9.564 | 0.000 | Stationary (1 %) | I(1) |
| Quantity | −3.392 | 0.052 | −3.960 | −3.410 | −3.120 | Borderline (≈5 %) | −4.999 | 0.000 | Stationary (1 %) | I(1) |
| Renewables | −4.113 | 0.006 | −3.960 | −3.410 | −3.120 | Stationary (1 %) | | | | I(0) |
| EU Gas | −2.262 | 0.455 | −3.960 | −3.410 | −3.120 | Non-stationary | −6.211 | 0.000 | Stationary (1 %) | I(1) |
| EU Electricity | −2.534 | 0.311 | −3.960 | −3.410 | −3.120 | Non-stationary | −4.567 | 0.001 | Stationary (1 %) | I(1) |
| EU Coal | −1.055 | 0.936 | −3.960 | −3.410 | −3.120 | Non-stationary | −6.719 | 0.000 | Stationary (1 %) | I(1) |
| Ceiling | −3.960 (approx.) | 1.000 | −3.960 | −3.410 | −3.120 | Non-stationary | −3.960 (approx.) | 1.000 | Non-stationary | *Exogenous Policy Indicator* |
| Capacity | −4.387 | 0.002 | −3.960 | −3.410 | −3.120 | Stationary (1 %) | | | | I(0) |

## Appendix 5. ARMAX(1,1)–GARCH(1,1) Estimation Results (Gaussian errors, robust SEs)

| Variable | Coefficient (Robust SE) | z | p-value / Significance |
| --- | ---: | ---: | ---: |
| **Dependent variable:** Δ Price | | | |
| Lagged Δ Price | 0.0529 (0.0081) | 6.53 | 0.000 *** |
| Lagged Δ Quantity | 0.0500 (0.0025) | 20.01 | 0.000 *** |
| Lagged Δ EU Gas Price | 0.0033 (0.0056) | 0.59 | 0.554 |
| Lagged Δ EU Electricity Price | 0.0029 (0.00024) | 11.78 | 0.000 *** |
| Lagged Δ EU Coal Price | −0.0018 (0.0025) | −0.72 | 0.470 |
| Renewable Output | 0.00012 (0.00005) | 2.58 | 0.010 ** |
| Total Capacity | −0.00008 (0.00056) | −1.47 | 0.142 |
| COVID Dummy | 0.00002 (0.00017) | 0.11 | 0.913 |
| Russia–Ukraine War Dummy | 0.00029 (0.00032) | 0.91 | 0.364 |
| **Hourly Dummies** *(Base: 09:00–10:00)* | | | |
| 00:00–01:00 | 0.2182 (0.0114) | 19.14 | 0.000 *** |
| 01:00–02:00 | 0.1087 (0.0096) | 11.39 | 0.000 *** |
| 02:00–03:00 | −0.0266 (0.0088) | −3.01 | 0.003 ** |
| 03:00–04:00 | 0.0319 (0.0099) | 3.21 | 0.001 *** |
| 04:00–05:00 | 0.0868 (0.0076) | 8.56 | 0.000 *** |
| 05:00–06:00 | 0.1342 (0.0094) | 14.13 | 0.000 *** |
| 06:00–07:00 | 0.1098 (0.0105) | 10.47 | 0.000 *** |
| 07:00–08:00 | 0.1336 (0.0099) | 13.47 | 0.000 *** |
| 08:00–09:00 | 0.2377 (0.0109) | 22.02 | 0.000 *** |
| 10:00–11:00 | 0.0678 (0.0069) | 9.85 | 0.000 *** |
| 11:00–12:00 | 0.0966 (0.0071) | 13.46 | 0.000 *** |
| 12:00–13:00 | −0.1060 (0.0084) | −13.18 | 0.000 *** |
| 13:00–14:00 | 0.2255 (0.0102) | 22.11 | 0.000 *** |
| 14:00–15:00 | 0.2157 (0.0100) | 21.60 | 0.000 *** |
| 15:00–16:00 | 0.0835 (0.0079) | 10.60 | 0.000 *** |
| 16:00–17:00 | 0.1595 (0.0088) | 18.03 | 0.000 *** |
| 17:00–18:00 | 0.1625 (0.0089) | 18.32 | 0.000 *** |
| 18:00–19:00 | 0.1096 (0.0090) | 11.75 | 0.000 *** |
| 19:00–20:00 | 0.1196 (0.0100) | 11.93 | 0.000 *** |
| 20:00–21:00 | 0.1146 (0.0084) | 13.67 | 0.000 *** |
| 21:00–22:00 | 0.0803 (0.0075) | 10.83 | 0.000 *** |
| 22:00–23:00 | 0.0323 (0.0078) | 4.13 | 0.000 *** |
| 23:00–00:00 | 0.0359 (0.0090) | 4.03 | 0.000 *** |

| Variable | Coefficient (Robust SE) | z | p-value / Significance |
| --- | ---: | ---: | ---: |
| Price Ceiling | 0.000031 (0.00014) | 0.22 | 0.824 |
| Constant | −0.1001 (0.0066) | −14.96 | 0.000 *** |
| **ARMA terms** | | | |
| AR(1) | 0.6639 (0.0080) | 83.39 | 0.000 *** |
| MA(1) | −0.9806 (0.0027) | −368.11 | 0.000 *** |
| **ARCH terms** | | | |
| ARCH(1) | 0.0737 (0.0055) | 13.31 | 0.000 *** |
| GARCH(1) | 0.9292 (0.0049) | 189.03 | 0.000 *** |
| Constant (variance eq.) | 0.00039 (0.00006) | 6.70 | 0.000 *** |

**Notes.** Sample period = 01 Dec 2017 02:00 – 30 Jun 2025 23:00; N = 66,454 observations. Wald $\chi^2(35) = 293800.42$ ($p < 0.001$). Model estimated by ARMAX(1,1)–GARCH(1,1) with Gaussian errors and robust (Huber–White) standard errors. Hourly dummies included (base hour = 09:00–10:00). *** $p < 0.01$, ** $p < 0.05$, * $p < 0.10$.

## Appendix 6. ARMAX(2,1)–GARCH(1,1) estimation results (Gaussian errors, robust SEs)

| Variable | Coefficient (Robust SE) | z | p-value / Significance |
| --- | ---: | ---: | ---: |
| **Dependent variable:** Δ Price | | | |
| Lagged Δ Price | 0.7359 (0.0069) | 106.08 | 0.000 *** |
| $\text{Lagged}^2$ Δ Price | −0.0750 (0.0069) | −10.93 | 0.000 *** |
| Lagged Δ Quantity | 0.0185 (0.0013) | 14.49 | 0.000 *** |
| Lagged Δ EU Gas Price | 0.0014 (0.0020) | 0.67 | 0.506 |
| Lagged Δ EU Electricity Price | 0.00095 (0.00015) | 6.52 | 0.000 *** |
| Lagged Δ EU Coal Price | −0.00073 (0.00093) | −0.79 | 0.429 |
| Renewable Output | 0.000047 (0.000015) | 3.10 | 0.002 *** |
| Total Capacity | −0.00028 (0.00019) | −1.52 | 0.128 |
| COVID Dummy | 0.000082 (0.00064) | 0.13 | 0.898 |
| Russia–Ukraine War Dummy | 0.000099 (0.00012) | 0.82 | 0.412 |
| **Hourly Dummies** *(Base: 09:00–10:00)* | | | |
| 00:00–01:00 | 0.3292 (0.0130) | 25.32 | 0.000 *** |
| 01:00–02:00 | 0.1117 (0.0102) | 10.92 | 0.000 *** |
| 02:00–03:00 | 0.0758 (0.0108) | 7.04 | 0.000 *** |
| 03:00–04:00 | 0.1788 (0.0117) | 15.30 | 0.000 *** |
| 04:00–05:00 | 0.2076 (0.0117) | 17.73 | 0.000 *** |
| 05:00–06:00 | 0.2282 (0.0115) | 19.81 | 0.000 *** |
| 06:00–07:00 | 0.1691 (0.0119) | 15.11 | 0.000 *** |
| 07:00–08:00 | 0.2444 (0.0120) | 20.51 | 0.000 *** |

| Variable | Coefficient (Robust SE) | z | p-value / Significance |
| --- | ---: | ---: | ---: |
| 08:00–09:00 | 0.2933 (0.0160) | 18.27 | 0.000 *** |
| 10:00–11:00 | 0.1660 (0.0104) | 16.02 | 0.000 *** |
| 11:00–12:00 | 0.1862 (0.0091) | 20.51 | 0.000 *** |
| 12:00–13:00 | −0.0294 (0.0089) | −3.34 | 0.000 *** |
| 13:00–14:00 | 0.4014 (0.0138) | 29.07 | 0.000 *** |
| 14:00–15:00 | 0.2319 (0.0102) | 23.15 | 0.000 *** |
| 15:00–16:00 | 0.0920 (0.0086) | 10.78 | 0.000 *** |
| 16:00–17:00 | 0.2338 (0.0104) | 22.55 | 0.000 *** |
| 17:00–18:00 | 0.2024 (0.0100) | 18.41 | 0.000 *** |
| 18:00–19:00 | −0.1459 (0.0093) | −15.62 | 0.000 *** |
| 19:00–20:00 | 0.1881 (0.0097) | 19.45 | 0.000 *** |
| 20:00–21:00 | 0.2274 (0.0098) | 23.16 | 0.000 *** |
| 21:00–22:00 | 0.1374 (0.0088) | 15.74 | 0.000 *** |
| 22:00–23:00 | 0.1118 (0.0085) | 13.15 | 0.000 *** |
| 23:00–00:00 | 0.1501 (0.0106) | 14.92 | 0.000 *** |
| Price Ceiling | 0.00000013 (0.0000051) | 0.03 | 0.979 |
| Constant | −0.1762 (0.0079) | −22.18 | 0.000 *** |
| **ARMA terms** | | | |
| AR(2) | 0.0060 (0.0076) | 0.78 | 0.435 |
| MA(1) | −0.9787 (0.0035) | −276.13 | 0.000 *** |
| **ARCH terms** | | | |
| ARCH(1) | 0.0773 (0.0056) | 13.73 | 0.000 *** |
| GARCH(1) | 0.9262 (0.0049) | 187.27 | 0.000 *** |
| Constant (variance eq.) | 0.00042 (0.00006) | 6.79 | 0.000 *** |

**Notes.** Sample period = 01 Dec 2017 03:00 – 30 Jun 2025 23:00; N = 66,453 observations. Wald $\chi^2(36) = 260625.42$ ($p < 0.001$). Model estimated by ARMAX(2,1)–GARCH(1,1) with Gaussian errors and robust (Huber–White) standard errors. Hourly dummies included (base hour = 09:00–10:00). *** $p < 0.01$, ** $p < 0.05$, * $p < 0.10$.

## Appendix 7. Comparison of ARMAX–GARCH Model Specifications Using Log-Likelihood, AIC, and BIC

| Model | Log-likelihood | AIC | BIC |
| --- | ---: | ---: | ---: |
| ARMAX(1,1)–GARCH(1,1) | −24,240.7 | 48,559.4 | 48,914.5 |
| ARMAX(2,1)–GARCH(1,1) | −16,1846.6 | 323,719.1 | 323,837.5 |

AIC = Akaike Information Criterion. BIC = Bayesian Information Criterion. Lower AIC and BIC values indicate better model performance after penalizing model complexity.

## Appendix 8. SARIMAX Benchmark and Robustness Check

| Variable | Coefficient | Std. Error | z | $p > \lvert z \rvert$ | 95% CI Lower | 95% CI Upper |
| --- | ---: | ---: | ---: | ---: | ---: | ---: |
| L.D(quantity) | 0.1591 | 0.00327 | 48.64 | 0.000 | 0.1527 | 0.1656 |
| L.D(EU gas price) | 0.0027 | 0.00150 | 2.62 | 0.009 | 0.0007 | 0.0048 |
| L.D(EU electricity price) | 0.0032 | 0.00096 | 33.77 | 0.000 | 0.0030 | 0.0034 |
| L.D(EU coal price) | −0.0040 | 0.00085 | −4.69 | 0.000 | −0.0057 | −0.0023 |
| Renewables | −0.0010 | 0.00223 | −0.47 | 0.638 | −0.0054 | 0.0033 |
| Capacity | −0.00038 | 0.00023 | −1.65 | 0.099 | −0.00076 | 0.00066 |
| COVID-19 dummy | −0.0073 | 0.00627 | −1.17 | 0.243 | −0.0174 | 0.0116 |
| Russia–Ukraine war dummy | 0.00099 | 0.00097 | 1.02 | 0.309 | −0.0010 | 0.0021 |
| Price ceiling | 0.00016 | 0.00052 | 0.32 | 0.749 | −0.00085 | 0.0012 |
| Constant | 0.0106 | 0.01038 | 1.02 | 0.306 | −0.0097 | 0.0309 |
| AR(1) | 0.6374 | 0.00155 | 410.86 | 0.000 | 0.6344 | 0.6405 |
| MA(1) | −0.9397 | 0.00074 | −1270.27 | 0.000 | −0.9412 | −0.9383 |
| SAR(1) | 0.9934 | 0.00024 | 4209.01 | 0.000 | 0.9929 | 0.9938 |
| SMA(1) | −0.9144 | 0.00082 | −1115.54 | 0.000 | −0.9161 | −0.9128 |
| σ (innovation std. dev.) | 0.5276 | 0.00046 | 1153.79 | 0.000 | 0.5267 | 0.5285 |

**Note.** SARIMAX(1,0,1)(1,0,1)[24] benchmark model with exogenous fundamentals (no hourly dummies). Dependent variable is ΔPrice. Sample covers 01 Dec 2017 03:00 – 30 Jun 2025 23:00 (66,454 obs.). Log-likelihood = −51,820.9. Seasonal AR(1)–MA(1)[24] terms capture 24-h cyclical dependence.

## Appendix 9. Top 237 Hourly Price Anomalies

| No | Date | Hour Interval | Standardized Residual (z-score) | Rank (z-score) |
| :---: | --- | :---: | :---: | :---: |
| 1 | 24 May 2025 | 07:00-08:00 | 4.771 | 85 |
| 2 | 23 May 2025 | 12:00-13:00 | 4.410 | 133 |
| 3 | 16 May 2025 | 07:00-08:00 | 4.012 | 214 |
| 4 | 16 April 2025 | 07:00-08:00 | 4.604 | 101 |
| 5 | 12 April 2025 | 07:00-08:00 | 4.523 | 119 |
| 6 | 11 April 2025 | 10:00-11:00 | 4.240 | 165 |
| 7 | 12 February 2025 | 07:00-08:00 | 4.169 | 178 |
| 8 | 1 February 2025 | 10:00-11:00 | 4.506 | 122 |
| 9 | 28 January 2025 | 10:00-11:00 | 4.703 | 93 |
| 10 | 18 January 2025 | 10:00-11:00 | 4.619 | 100 |
| 11 | 23 December 2024 | 19:00-20:00 | 5.270 | 53 |
| 12 | 10 December 2024 | 12:00-13:00 | 4.295 | 157 |

| No | Date | Hour Interval | Standardized Residual (z-score) | Rank (z-score) |
|---|---|---|---|---|
| 13 | 20 November 2024 | 12:00-13:00 | 5.127 | 62 |
| 14 | 15 November 2024 | 06:00-07:00 | 4.062 | 206 |
| 15 | 16 October 2024 | 12:00-13:00 | 4.373 | 140 |
| 16 | 11 October 2024 | 12:00-13:00 | 4.593 | 103 |
| 17 | 10 October 2024 | 12:00-13:00 | 5.078 | 65 |
| 18 | 8 October 2024 | 12:00-13:00 | 4.526 | 117 |
| 19 | 4 October 2024 | 12:00-13:00 | 4.134 | 187 |
| 20 | 27 September 2024 | 12:00-13:00 | 4.561 | 107 |
| 21 | 27 July 2024 | 07:00-08:00 | 3.995 | 217 |
| 22 | 24 July 2024 | 07:00-08:00 | 3.929 | 231 |
| 23 | 19 July 2024 | 07:00-08:00 | 4.296 | 156 |
| 24 | 18 July 2024 | 06:00-07:00 | 3.948 | 225 |
| 25 | 15 July 2024 | 07:00-08:00 | 4.036 | 211 |
| 26 | 14 July 2024 | 07:00-08:00 | 5.971 | 30 |
| 27 | 13 July 2024 | 07:00-08:00 | 4.982 | 69 |
| 28 | 15 June 2024 | 07:00-08:00 | 6.098 | 28 |
| 29 | 14 June 2024 | 12:00-13:00 | 3.970 | 223 |
| 30 | 19 May 2024 | 07:00-08:00 | 4.588 | 104 |
| 31 | 28 April 2024 | 07:00-08:00 | 5.586 | 42 |
| 32 | 31 March 2024 | 07:00-08:00 | 6.146 | 27 |
| 33 | 24 March 2024 | 08:00-09:00 | 6.256 | 24 |
| 34 | 22 March 2024 | 13:00-14:00 | 3.945 | 226 |
| 35 | 17 March 2024 | 08:00-09:00 | 3.977 | 221 |
| 36 | 10 March 2024 | 10:00-11:00 | 4.311 | 154 |
| 37 | 8 March 2024 | 13:00-14:00 | 4.777 | 84 |
| 38 | 7 March 2024 | 12:00-13:00 | 4.365 | 142 |
| 39 | 5 March 2024 | 10:00-11:00 | 4.508 | 121 |
| 40 | 3 March 2024 | 10:00-11:00 | 5.163 | 61 |
| 41 | 29 February 2024 | 12:00-13:00 | 4.180 | 174 |
| 42 | 28 February 2024 | 12:00-13:00 | 4.323 | 152 |
| 43 | 10 February 2024 | 10:00-11:00 | 4.222 | 168 |
| 44 | 2 February 2024 | 13:00-14:00 | 4.798 | 82 |
| 45 | 20 January 2024 | 22:00-23:00 | 4.278 | 160 |
| 46 | 18 January 2024 | 02:00-03:00 | 6.505 | 18 |

| No | Date | Hour Interval | Standardized Residual (z-score) | Rank (z-score) |
| --- | --- | --- | --- | --- |
| 47 | 15 January 2024 | 01:00-02:00 | 4.255 | 162 |
| 48 | 6 January 2024 | 11:00-12:00 | 4.872 | 73 |
| 49 | 13 December 2023 | 19:00-20:00 | 4.751 | 86 |
| 50 | 1 December 2023 | 12:00-13:00 | 3.908 | 235 |
| 51 | 27 October 2023 | 12:00-13:00 | 4.557 | 108 |
| 52 | 22 October 2023 | 09:00-10:00 | 4.624 | 99 |
| 53 | 20 October 2023 | 12:00-13:00 | 4.393 | 135 |
| 54 | 15 October 2023 | 07:00-08:00 | 4.975 | 71 |
| 55 | 13 October 2023 | 12:00-13:00 | 4.545 | 112 |
| 56 | 10 October 2023 | 23:00-00:00 | 4.344 | 149 |
| 57 | 17 September 2023 | 08:00-09:00 | 4.242 | 164 |
| 58 | 30 August 2023 | 07:00-08:00 | 4.239 | 166 |
| 59 | 17 August 2023 | 08:00-09:00 | 4.076 | 204 |
| 60 | 16 August 2023 | 08:00-09:00 | 4.009 | 215 |
| 61 | 8 August 2023 | 08:00-09:00 | 4.150 | 182 |
| 62 | 3 August 2023 | 08:00-09:00 | 3.923 | 232 |
| 63 | 26 July 2023 | 08:00-09:00 | 4.180 | 173 |
| 64 | 23 July 2023 | 14:00-15:00 | 4.115 | 192 |
| 65 | 25 February 2023 | 12:00-13:00 | 4.236 | 167 |
| 66 | 12 February 2023 | 22:00-23:00 | 4.545 | 110 |
| 67 | 11 February 2023 | 17:00-18:00 | 4.113 | 193 |
| 68 | 28 January 2023 | 07:00-08:00 | 4.040 | 210 |
| 69 | 25 January 2023 | 08:00-09:00 | 4.282 | 159 |
| 70 | 31 December 2022 | 08:00-09:00 | 4.364 | 143 |
| 71 | 18 December 2022 | 16:00-17:00 | 3.956 | 224 |
| 72 | 4 December 2022 | 01:00-02:00 | 4.481 | 125 |
| 73 | 30 November 2022 | 04:00-05:00 | 3.919 | 233 |
| 74 | 16 November 2022 | 22:00-23:00 | 4.339 | 150 |
| 75 | 17 October 2022 | 08:00-09:00 | 4.392 | 136 |
| 76 | 2 September 2022 | 00:00-01:00 | 4.155 | 180 |
| 77 | 13 August 2022 | 00:00-01:00 | 5.235 | 57 |
| 78 | 7 August 2022 | 07:00-08:00 | 4.566 | 106 |
| 79 | 31 July 2022 | 20:00-21:00 | 4.526 | 116 |
| 80 | 30 July 2022 | 20:00-21:00 | 4.116 | 191 |

| No | Date | Hour Interval | Standardized Residual (z-score) | Rank (z-score) |
| --- | --- | --- | --- | --- |
| 81 | 25 July 2022 | 08:00-09:00 | 3.901 | 237 |
| 82 | 19 June 2022 | 05:00-06:00 | 5.536 | 43 |
| 83 | 12 June 2022 | 07:00-08:00 | 4.798 | 83 |
| 84 | 26 May 2022 | 08:00-09:00 | 4.478 | 127 |
| 85 | 5 May 2022 | 00:00-01:00 | 3.903 | 236 |
| 86 | 3 May 2022 | 00:00-01:00 | 5.623 | 40 |
| 87 | 28 April 2022 | 06:00-07:00 | 4.676 | 95 |
| 88 | 27 April 2022 | 06:00-07:00 | 5.239 | 56 |
| 89 | 17 April 2022 | 07:00-08:00 | 4.810 | 81 |
| 90 | 16 April 2022 | 06:00-07:00 | 4.128 | 189 |
| 91 | 1 April 2022 | 12:00-13:00 | 3.987 | 219 |
| 92 | 1 April 2022 | 00:00-01:00 | 14.180 | 1 |
| 93 | 20 March 2022 | 08:00-09:00 | 4.666 | 97 |
| 94 | 9 March 2022 | 03:00-04:00 | 5.383 | 49 |
| 95 | 6 March 2022 | 08:00-09:00 | 4.337 | 151 |
| 96 | 19 February 2022 | 12:00-13:00 | 9.552 | 4 |
| 97 | 6 February 2022 | 08:00-09:00 | 7.226 | 13 |
| 98 | 2 February 2022 | 00:00-01:00 | 5.083 | 64 |
| 99 | 24 January 2022 | 23:00-00:00 | 6.083 | 29 |
| 100 | 24 January 2022 | 04:00-05:00 | 4.147 | 185 |
| 101 | 9 January 2022 | 00:00-01:00 | 4.353 | 146 |
| 102 | 24 December 2021 | 23:00-00:00 | 4.169 | 177 |
| 103 | 24 December 2021 | 07:00-08:00 | 4.271 | 161 |
| 104 | 1 December 2021 | 08:00-09:00 | 4.040 | 209 |
| 105 | 23 November 2021 | 14:00-15:00 | 4.139 | 186 |
| 106 | 24 October 2021 | 08:00-09:00 | 3.915 | 234 |
| 107 | 3 October 2021 | 18:00-19:00 | 4.201 | 171 |
| 108 | 26 September 2021 | 19:00-20:00 | 4.131 | 188 |
| 109 | 7 August 2021 | 06:00-07:00 | 8.087 | 9 |
| 110 | 4 August 2021 | 06:00-07:00 | 4.978 | 70 |
| 111 | 8 July 2021 | 23:00-00:00 | 4.632 | 98 |
| 112 | 6 July 2021 | 05:00-06:00 | 4.029 | 212 |
| 113 | 19 June 2021 | 20:00-21:00 | 4.737 | 89 |
| 114 | 6 June 2021 | 07:00-08:00 | 4.709 | 91 |

| No | Date | Hour Interval | Standardized Residual (z-score) | Rank (z-score) |
| --- | --- | --- | --- | --- |
| 115 | 30 May 2021 | 20:00-21:00 | 5.729 | 37 |
| 116 | 23 May 2021 | 07:00-08:00 | 5.434 | 45 |
| 117 | 18 May 2021 | 17:00-18:00 | 4.194 | 172 |
| 118 | 1 May 2021 | 06:00-07:00 | 5.883 | 32 |
| 119 | 24 April 2021 | 07:00-08:00 | 5.265 | 55 |
| 120 | 18 April 2021 | 06:00-07:00 | 4.436 | 131 |
| 121 | 17 April 2021 | 09:00-10:00 | 4.539 | 114 |
| 122 | 18 March 2021 | 19:00-20:00 | 4.382 | 137 |
| 123 | 17 March 2021 | 19:00-20:00 | 5.437 | 44 |
| 124 | 12 March 2021 | 19:00-20:00 | 5.429 | 46 |
| 125 | 25 February 2021 | 01:00-02:00 | 4.360 | 145 |
| 126 | 24 January 2021 | 08:00-09:00 | 6.770 | 15 |
| 127 | 7 January 2021 | 08:00-09:00 | 5.068 | 67 |
| 128 | 23 December 2020 | 17:00-18:00 | 12.154 | 3 |
| 129 | 2 December 2020 | 17:00-18:00 | 7.371 | 10 |
| 130 | 28 November 2020 | 18:00-19:00 | 4.374 | 139 |
| 131 | 27 November 2020 | 16:00-17:00 | 8.452 | 6 |
| 132 | 23 November 2020 | 17:00-18:00 | 9.261 | 5 |
| 133 | 17 November 2020 | 17:00-18:00 | 4.742 | 88 |
| 134 | 16 November 2020 | 17:00-18:00 | 8.167 | 8 |
| 135 | 30 October 2020 | 16:00-17:00 | 4.820 | 79 |
| 136 | 15 October 2020 | 15:00-16:00 | 5.002 | 68 |
| 137 | 14 October 2020 | 18:00-19:00 | 4.569 | 105 |
| 138 | 12 October 2020 | 17:00-18:00 | 7.276 | 11 |
| 139 | 28 September 2020 | 16:00-17:00 | 8.226 | 7 |
| 140 | 17 September 2020 | 16:00-17:00 | 13.066 | 2 |
| 141 | 17 September 2020 | 15:00-16:00 | 5.314 | 51 |
| 142 | 7 September 2020 | 16:00-17:00 | 4.322 | 153 |
| 143 | 7 September 2020 | 14:00-15:00 | 6.456 | 19 |
| 144 | 9 August 2020 | 06:00-07:00 | 4.552 | 109 |
| 145 | 2 August 2020 | 06:00-07:00 | 4.176 | 175 |
| 146 | 30 July 2020 | 08:00-09:00 | 4.150 | 181 |
| 147 | 10 July 2020 | 00:00-01:00 | 4.173 | 176 |
| 148 | 13 April 2020 | 00:00-01:00 | 4.159 | 179 |

| No | Date | Hour Interval | Standardized Residual (z-score) | Rank (z-score) |
|---|---|---|---|---|
| 149 | 21 March 2020 | 00:00-01:00 | 4.825 | 78 |
| 150 | 1 March 2020 | 00:00-01:00 | 4.539 | 113 |
| 151 | 26 February 2020 | 13:00-14:00 | 3.972 | 222 |
| 152 | 22 February 2020 | 16:00-17:00 | 4.372 | 141 |
| 153 | 21 February 2020 | 04:00-05:00 | 4.403 | 134 |
| 154 | 16 February 2020 | 02:00-03:00 | 5.121 | 63 |
| 155 | 13 February 2020 | 04:00-05:00 | 4.208 | 170 |
| 156 | 9 February 2020 | 06:00-07:00 | 3.944 | 227 |
| 157 | 7 February 2020 | 00:00-01:00 | 6.843 | 14 |
| 158 | 26 January 2020 | 08:00-09:00 | 4.846 | 74 |
| 159 | 24 January 2020 | 04:00-05:00 | 4.123 | 190 |
| 160 | 19 January 2020 | 08:00-09:00 | 4.051 | 207 |
| 161 | 5 January 2020 | 23:00-00:00 | 4.674 | 96 |
| 162 | 29 December 2019 | 01:00-02:00 | 4.523 | 118 |
| 163 | 21 December 2019 | 03:00-04:00 | 4.709 | 92 |
| 164 | 8 December 2019 | 08:00-09:00 | 5.301 | 52 |
| 165 | 1 December 2019 | 07:00-08:00 | 3.982 | 220 |
| 166 | 29 November 2019 | 03:00-04:00 | 5.712 | 38 |
| 167 | 24 November 2019 | 07:00-08:00 | 4.595 | 102 |
| 168 | 17 November 2019 | 03:00-04:00 | 4.111 | 195 |
| 169 | 15 November 2019 | 00:00-01:00 | 5.795 | 35 |
| 170 | 10 November 2019 | 08:00-09:00 | 6.279 | 23 |
| 171 | 25 October 2019 | 00:00-01:00 | 4.080 | 202 |
| 172 | 24 October 2019 | 00:00-01:00 | 3.995 | 218 |
| 173 | 21 October 2019 | 00:00-01:00 | 4.049 | 208 |
| 174 | 20 October 2019 | 08:00-09:00 | 6.432 | 21 |
| 175 | 9 October 2019 | 00:00-01:00 | 4.833 | 76 |
| 176 | 7 October 2019 | 23:00-00:00 | 5.594 | 41 |
| 177 | 29 September 2019 | 03:00-04:00 | 4.064 | 205 |
| 178 | 22 September 2019 | 00:00-01:00 | 5.266 | 54 |
| 179 | 1 September 2019 | 03:00-04:00 | 3.935 | 230 |
| 180 | 31 August 2019 | 06:00-07:00 | 4.351 | 147 |
| 181 | 18 August 2019 | 09:00-10:00 | 5.855 | 33 |
| 182 | 11 August 2019 | 02:00-03:00 | 6.658 | 16 |

| No | Date | Hour Interval | Standardized Residual (z-score) | Rank (z-score) |
|---|---|---|---|---|
| 183 | 28 July 2019 | 09:00-10:00 | 4.479 | 126 |
| 184 | 14 July 2019 | 09:00-10:00 | 4.081 | 201 |
| 185 | 26 June 2019 | 05:00-06:00 | 4.492 | 124 |
| 186 | 10 June 2019 | 07:00-08:00 | 4.009 | 216 |
| 187 | 6 May 2019 | 08:00-09:00 | 4.113 | 194 |
| 188 | 21 March 2019 | 03:00-04:00 | 4.440 | 130 |
| 189 | 16 March 2019 | 02:00-03:00 | 4.111 | 196 |
| 190 | 8 March 2019 | 02:00-03:00 | 5.203 | 59 |
| 191 | 15 February 2019 | 00:00-01:00 | 4.377 | 138 |
| 192 | 29 December 2018 | 22:00-23:00 | 3.936 | 229 |
| 193 | 9 December 2018 | 02:00-03:00 | 4.361 | 144 |
| 194 | 5 December 2018 | 19:00-20:00 | 6.219 | 26 |
| 195 | 30 November 2018 | 02:00-03:00 | 4.347 | 148 |
| 196 | 24 November 2018 | 03:00-04:00 | 4.287 | 158 |
| 197 | 16 November 2018 | 04:00-05:00 | 7.230 | 12 |
| 198 | 14 November 2018 | 03:00-04:00 | 5.419 | 47 |
| 199 | 13 November 2018 | 04:00-05:00 | 4.083 | 200 |
| 200 | 12 November 2018 | 04:00-05:00 | 5.683 | 39 |
| 201 | 9 November 2018 | 04:00-05:00 | 6.451 | 20 |
| 202 | 7 November 2018 | 04:00-05:00 | 6.230 | 25 |
| 203 | 4 November 2018 | 07:00-08:00 | 4.458 | 129 |
| 204 | 3 November 2018 | 17:00-18:00 | 4.545 | 111 |
| 205 | 1 November 2018 | 04:00-05:00 | 5.069 | 66 |
| 206 | 25 October 2018 | 02:00-03:00 | 4.695 | 94 |
| 207 | 21 October 2018 | 02:00-03:00 | 6.362 | 22 |
| 208 | 17 October 2018 | 02:00-03:00 | 4.732 | 90 |
| 209 | 12 October 2018 | 04:00-05:00 | 5.327 | 50 |
| 210 | 10 October 2018 | 03:00-04:00 | 4.742 | 87 |
| 211 | 5 October 2018 | 02:00-03:00 | 5.960 | 31 |
| 212 | 2 October 2018 | 03:00-04:00 | 4.533 | 115 |
| 213 | 15 September 2018 | 06:00-07:00 | 6.574 | 17 |
| 214 | 13 September 2018 | 06:00-07:00 | 4.519 | 120 |
| 215 | 9 September 2018 | 06:00-07:00 | 4.827 | 77 |
| 216 | 8 September 2018 | 06:00-07:00 | 4.430 | 132 |

| No | Date | Hour Interval | Standardized Residual (z-score) | Rank (z-score) |
| --- | --- | --- | --- | --- |
| 217 | 7 September 2018 | 06:00-07:00 | 4.243 | 163 |
| 218 | 5 September 2018 | 06:00-07:00 | 4.302 | 155 |
| 219 | 2 September 2018 | 06:00-07:00 | 5.209 | 58 |
| 220 | 1 September 2018 | 06:00-07:00 | 5.729 | 36 |
| 221 | 30 August 2018 | 06:00-07:00 | 4.818 | 80 |
| 222 | 19 August 2018 | 06:00-07:00 | 4.887 | 72 |
| 223 | 15 August 2018 | 03:00-04:00 | 5.386 | 48 |
| 224 | 12 August 2018 | 04:00-05:00 | 3.936 | 228 |
| 225 | 12 August 2018 | 03:00-04:00 | 5.833 | 34 |
| 226 | 1 August 2018 | 08:00-09:00 | 4.079 | 203 |
| 227 | 28 July 2018 | 06:00-07:00 | 5.189 | 60 |
| 228 | 15 July 2018 | 06:00-07:00 | 4.109 | 197 |
| 229 | 15 July 2018 | 04:00-05:00 | 4.025 | 213 |
| 230 | 8 June 2018 | 08:00-09:00 | 4.148 | 183 |
| 231 | 31 May 2018 | 04:00-05:00 | 4.210 | 169 |
| 232 | 27 May 2018 | 04:00-05:00 | 4.503 | 123 |
| 233 | 24 February 2018 | 08:00-09:00 | 4.108 | 198 |
| 234 | 15 February 2018 | 02:00-03:00 | 4.476 | 128 |
| 235 | 30 January 2018 | 17:00-18:00 | 4.843 | 75 |
| 236 | 20 January 2018 | 17:00-18:00 | 4.147 | 184 |
| 237 | 31 December 2017 | 06:00-07:00 | 4.084 | 199 |

### Appendix 10. Data and Estimation Files for Replication

The complete replication package, including all dataset, estimation results, and code necessary to reproduce the findings, is provided as supplementary material to this paper.

## Appendix A. Supplementary data

Supplementary data to this article can be found online at https://doi.org/10.1016/j.jcomm.2026.100546.